\documentclass[letterpaper, 11 pt, conference]{article}

\usepackage{algorithm}
\usepackage{amsfonts}
\usepackage{algpseudocode}
\usepackage{amsmath}
\usepackage{color}
\usepackage{wrapfig}

\usepackage[margin=1in]{geometry}

\usepackage{graphicx}
\usepackage{multirow}
\usepackage[bottom]{footmisc}
\usepackage{floatflt}
 \usepackage[style=numeric, sorting=none, backend=biber]{biblatex}
\usepackage{subfigure}
\usepackage{epstopdf,float,amsfonts}
\usepackage{microtype}
\newenvironment{keywords}{\par\noindent}{\par}
\title{\bf Graph Neural Modeling for a Class of Networked Lorenz Attractors with Multi-Regime Dynamics}
\usepackage{times}

\author{%
 Sayak Mukherjee \\
 Pacific Northwest National Laboratory,\\ Richland, WA, USA
}
\date{}

\begin{document}
\maketitle

\begin{abstract}%

Interaction between chaotic attractors in a networked dynamic system (NDS) remains an
intriguing problem in complex networks. Dynamical coupling between such attractors can give
rise to emergent complex behaviors. This work considers a class of networked chaotic attractors
with individual node-level Lorenz attractors coupled through a cross-state interaction over a random graph, and first analyzes the interconnected chaotic properties
based on trajectory data. We first show that the coupled network exhibits two dynamical regimes: a strongly chaotic initial transient, followed by a much less chaotic, intermittent regime near a coupling-displaced equilibrium. We subsequently formalize the coupled Lorenz attractor learning problem as approximated by a residual GNN operator with different message passing architectures. We consider a set of dynamical properties such as valid prediction time and Lyapunov exponent of the learned map, and phase-space distribution-based statistics computed separately in each regime. We consider a detailed analysis with Erdős–Rényi graph, and subsequently extend the analysis to Watts–Strogatz, and Barabási–Albert based interaction topologies. Across different graph-based message passing architectures and interaction topologies, we find that all learned operators produce bounded autoregressive rollouts over the evaluated prediction horizon, and reproduce the coupling-induced geometry of the attractor. The graph transformer is the most accurate in short-term prediction, in the rate of error growth, and in the state statistics of the chaotic transient on all three graphs, whereas the fidelity of the post-transient statistics, which the models reach only by extrapolating beyond the training data, depends on both the architecture and the interaction topology.

\end{abstract}


\section{Introduction}

Studies involving chaotic dynamic systems have intrigued researchers in the areas of nonlinear dynamics and complex systems interactions. Such dynamic behavior is prevalent in applications such as weather forecasting \cite{bauer2015quiet}, atmospheric chemistry \cite{bocquet2015data}, turbulent flow \cite{clark2020chaos}, power grids \cite{halekotte2021transient}, brain complexities in neuroscience \cite{mosheiff2023chaotic}, etc. Chaotic behavior is characterized by the high sensitivity of the dynamical system to its initial condition.  Existing literature in AI/ML have investigated utilization of some of the neural models to predict the dynamics of a chaotic system. Data-driven predictions of a multiscale Lorenz chaotic system has been performed using reservoir computing \cite{pathak2018model}, long short term memory networks \cite{vlachas2018data}, etc. \cite{li2021learning} presents a machine
learning framework for learning underlying operators for dissipative chaotic
systems, that captures short-time
trajectories and long-time statistical behavior. \cite{kennedy2024data} uses discrete-temporal Sobolev networks to capture the predictive behavior of chaotic systems in an interpretable way. \cite{chakraborty2024divide} advances neural ordinary differential equation (NODE) method with the multi-step penalties.  On the models utilized for chaotic system research, the Lorenz system, first introduced by Edward Lorenz in 1963 \cite{lorenz1963deterministic}, was originally proposed as a simplified model for atmospheric convection. It is defined by three coupled, nonlinear differential equations:

\[
\dot{x} = \sigma (y - x), \qquad
\dot{y} = x(\rho - z) - y, \qquad
\dot{z} = xy - \beta z,
\]

where $\sigma$, $\rho$, and $\beta$ are system parameters (\( \sigma \) is the Prandtl number, \( \rho \) is the Rayleigh number, and  \( \beta \) is a geometric factor). Lorenz demonstrated that, for certain parameter choices, the system exhibits chaotic trajectories \cite{sparrow1982lorenz}. The Lorenz attractor is a strange attractor with a fractal geometry, characterized by extreme sensitivity to initial conditions: infinitesimal differences in starting points yield vastly divergent trajectories over time, which is the hallmark of chaos \cite{strogatz2018nonlinear}. Since its introduction, the Lorenz system has been widely studied across diverse domains such as meteorology, fluid mechanics, and nonlinear electrical circuits. Its mathematical simplicity, coupled with its rich dynamics, has established it as a canonical benchmark for investigating chaotic behavior in nonlinear dynamical systems \cite{hilborn2000chaos}.

When such chaotic agents are coupled over a dynamical network, the interactions become even more complex.  This coupling introduces an additional layer of complexity, since the dynamics of each node (e.g., a Lorenz system) are influenced by its interactions with other nodes. Such networked chaotic systems are commonly represented using graphs, where nodes correspond to individual dynamical systems and edges capture the coupling relationships between them \cite{boccaletti2006complex}. \cite{pecora1990synchronization} demonstrated that, under appropriate coupling conditions, chaotic systems can achieve synchronization despite each system retaining its inherently chaotic dynamics. Chaotic dynamics can also change regime over time, e.g., transient chaos that gives way to a different long-time behavior \cite{grebogi1983crises, lai2011transient}, or coupling-induced suppression of oscillations \cite{saxena2012amplitude}. On the area of networked dynamical systems (NDS), graph neural network (GNN) based predictive models have been introduced and explored \cite{battaglia2016interaction, li2018learning, raissi2019physics, sanchez2020learning, schuetz2022combinatorial, mukherjee2022learning}.  Recent advances in GNNs have introduced powerful methodologies for extracting knowledge from graph-structured data. Unlike conventional machine learning techniques, GNNs are well-suited to capture the intricacies of complex networked systems \cite{bronstein2017geometric}. In the setting of dynamical systems, GNNs provide a framework to learn how local node interactions, such as the influence of neighboring state variables, collectively shape the global system behavior.

In this work, we focus on a class of networked chaotic attractors where a large-scale distributed multi-agent model utilizes individual Lorenz dynamics in its nodes with additional cross-state coupling. This differs from the widely used Lorenz-96 model \cite{lorenz1996predictability}, in which scalar, non-chaotic sites on a ring become chaotic only through their advective coupling: here, every node is itself a chaotic Lorenz system, the coupling acts over a random graph, and, as shown in Section 2, it suppresses rather than enhances chaos over long times. First part of the paper analyzes the behavioral traits of such networked chaotic attractor system. Subsequently, we look into the predictive performance of few different types of state-of-the-art graph neural models. We mainly ask the following questions:

\begin{itemize}
    \item \textbf{RQ1:} When individual nodal chaotic attractors (Lorenz attractors in this study) are dynamically coupled through a random network topology, what emergent behaviors arise in terms of their collective chaotic properties, the dynamical regimes, and ergodicity, as observed from the resulting trajectory data?

    \item \textbf{RQ2:} Given trajectory data from such a networked system, how well can advanced graph neural architectures learn its dynamics, both in terms of short-term predictability and statistics of the states they visit over long autoregressive rollouts?
\end{itemize}

The main contributions of this paper are as follows.
\begin{itemize}
    \item \textit{Characterization of the networked attractor:} We show from trajectory data that the coupled system exhibits two dynamical regimes: a strongly chaotic initial transient, with largest Lyapunov exponent $\lambda_{\max}\approx 1.09$, in which the nodes behave like nearly independent Lorenz systems, followed by a weakly chaotic, intermittent regime near a coupling-displaced equilibrium (asymptotic $\lambda_{\max}\approx 0.23$ on an Erd\H{o}s--R\'enyi graph), in which long quiet phases alternate with chaotic bursts. The finite-time averages of individual nodes exhibit strong initial-condition dependence during the transient, whereas their convergence at longer times, around a single, displaced lobe, provides numerical evidence of ergodic-like behavior.
    \item \textit{Autoregressive graph neural modeling:} We formulate the learning problem as the approximation of the one-step flow map of the network by a GNN operator acting on the nodal states, in a residual form with a fixed increment scaling, and train it with a multi-step (unrolled) loss so that the learned map produces bounded, accurate long autoregressive rollouts. Four representative architectures, the graph convolutional network (GCN), the graph attention network (GAT), the graph isomorphism network (GIN), and the graph transformer (GT), are compared in an identical setting.
    \item \textit{A dynamical and statistical evaluation setup:} We evaluate the learned models in fully autoregressive rollouts with complementary dynamical metrics (valid prediction time and largest Lyapunov exponent of the learned map) and phase-space distribution distances (sliced Wasserstein distance, maximum mean discrepancy, Jensen--Shannon divergence of occupancy histograms, and marginal Wasserstein distances), computed separately in the transient and in the post-transient regime. Since the models are trained only on the initial transient, this protocol probes their generalization beyond the training regime.
    \item \textit{Findings across architectures and topologies:} All four architectures yield bounded rollouts over the evaluated horizon that reproduce the coupling-induced geometry of the attractor. The graph transformer gives the longest valid prediction time, the most faithful rate of error growth, and the closest state distributions during the chaotic transient, consistently on Erd\H{o}s--R\'enyi, Watts--Strogatz, and Barab\'asi--Albert graphs. The accuracy of the post-transient statistics, which the models reach only by extrapolating beyond the training data, depends on both the architecture and the interaction topology.
\end{itemize}

The remainder of the paper is organized as follows. Section 2 introduces the class of networked chaotic attractors, the interaction structure, datasets, and analyzes their chaotic properties, dynamical regimes, and ergodicity (RQ1). Section 3 presents the autoregressive graph neural models, the training procedure, the evaluation protocol, and the results on the Erd\H{o}s--R\'enyi graph (RQ2). Section \ref{sec:topology} extends the evaluation to Watts--Strogatz and Barab\'asi--Albert interaction topologies, and Section 5 concludes the paper. The Supplementary Materials detail the random graph model, the evaluation metrics, the GNN implementations, and additional results.

\begin{figure}[t!]
    \centering
    \includegraphics[trim=1cm 2cm 3cm 2cm, width=0.44\linewidth]{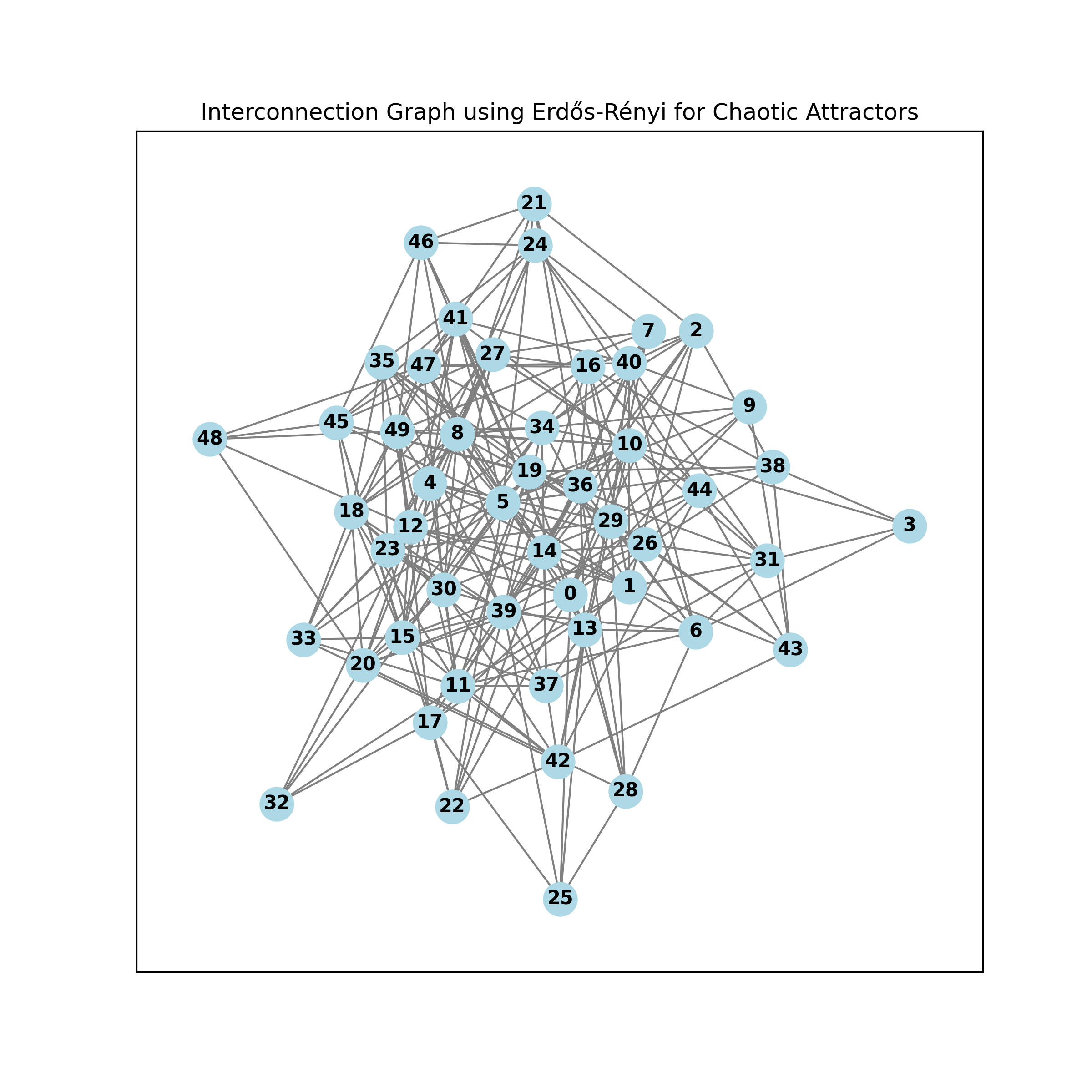}
    \caption{Interconnection structure of the networked dynamic system of chaotic attractors based on Erd\H{o}s--R\'enyi}
    \label{fig:graph}
    \vspace{-0.5 cm}
\end{figure}

\section{A Class of Networked Chaotic Attractors}
This work considers complex dynamic behaviors caused due to interacting chaotic attractors. We consider the Lorenz attractor dynamics as described in Introduction for individual nodes, and a system of coupled chaotic oscillators with $N$ nodes.
 In the networked dynamical setting, the evolution of each node is influenced by the dynamics of its neighbors, and can be expressed in the general form
\begin{align}
    \dot{\zeta}_i = f_i(\zeta_i) + \sum_{j \in \mathcal{N}_i} \xi_j, \quad {\zeta_i(0)} \sim \mathcal{D},
\end{align}
where $\zeta_i = [x_i \; y_i \; z_i]^T$ is the state vector of node $i$, and $\xi_j$ denotes the contribution from neighbor $j$ with the initial condition sampled from a distribution $\mathcal{D}$. In this work, we focus on a specific form of coupling where the first state $x_i$ of each node is influenced by the third state $z_j$ of its neighbors. Accordingly, the dynamics of node $i$ $f_i(.), \xi_j$ are given by
\begin{align}
\dot{x}_i = \sigma (y_i - x_i) + I_i,
\dot{y}_i = x_i(\rho - z_i) - y_i,
\dot{z}_i = x_i y_i - \beta z_i, \label{eq:dyn_node}
\end{align}
where the influence term $I_i$ is computed as the average of the $z$-states of its neighbors signifying cross-channel coupling, convective intensity is influenced by large-scale vertical temperature structure:
\begin{equation}
I_i =
\begin{cases}
\dfrac{1}{|\mathcal{N}(i)|} \displaystyle\sum_{j \in \mathcal{N}(i)} z_j, & \text{if } |\mathcal{N}(i)| > 0, \\[12pt]
0, & \text{if } |\mathcal{N}(i)| = 0,
\end{cases} \label{eq:influence}
\end{equation}
with $\mathcal{N}(i)$ denoting the neighbor set of node $i$ in the underlying communication graph $G=(V,E)$. This interaction captures the mean interactions from its graph neighbors, the mechanism of which is discussed next.

\subsection*{Interaction structure}
The interaction between nodes is modeled by a graph, where each node is a Lorenz system, and edges represent connections between nodes. The network is defined by an adjacency matrix \( A \), where each element \( A_{ij} \) represents the connection strength between node $i$ and node $j$:
$
A_{ij} =
    1 \;\; $if node $i$ is connected to node $j$, else $0$.
\begin{figure}[b!]
    \centering
\includegraphics[width=\linewidth]{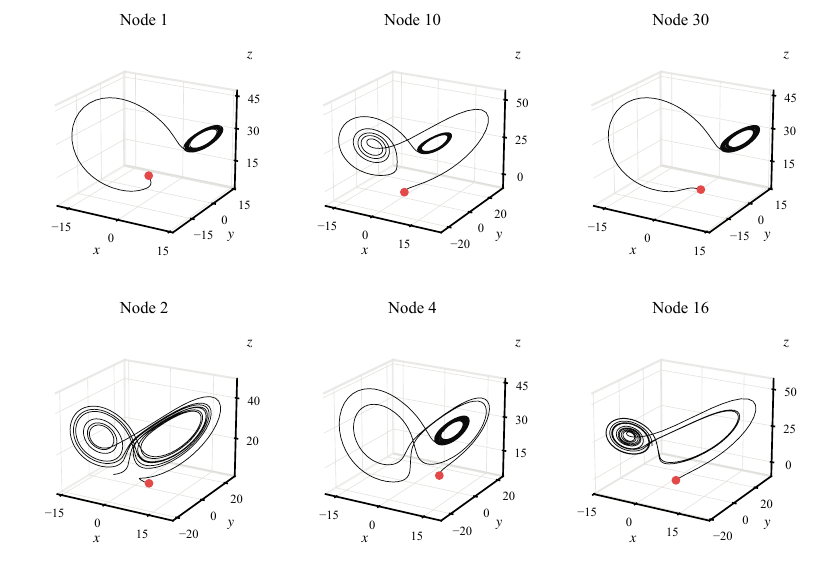}
    \caption{Phase-space trajectories $(x_i, y_i, z_i)$ of six nodes of the chaotic NDS (Erdős–Rényi graph) over the stored window $0\le t\le 10$, for one initial condition (the test initial condition used in Fig.~\ref{fig:portraits}); the red dot marks the initial state. Top: nodes $1$, $10$, and $30$, as in Fig.~\ref{fig:portraits}. Bottom: nodes that visit both lobes during the transient.}
    \label{fig:traj}
\end{figure}
The total influence on node $i$ is the weighted sum of the third state $z_j$ of its neighbors $j$: $
\sum_{j \in \mathcal{N}(i)} \alpha_{ij} z_j,
$
where the weights \( \alpha_{ij} \) can be constants or functions of time, depending on the model specification. To model the interaction between the nodes in our dynamical system, we used the Erdős-Rényi random graph model for the initial exposition of the study, and later used Watts–Strogatz and Barabási–Albert interaction topologies for extensive evaluations. The Erdős-Rényi model is widely used in network theory and is particularly useful for generating random graphs with a specified probability of edge creation between nodes. The Erdős-Rényi model, denoted as $G(n, p)$, generates a graph with $n$ nodes, where each possible edge between any pair of nodes is included with a probability $p$. The graph is undirected without self-loop.
In our network of $N$ nodes, each node represents a Lorenz system. We want to introduce sparse interactions between these nodes. We use the Erdős-Rényi graph model \cite{erdHos1960evolution} $G(N, p)$, where $N = 50$, and  $p = 0.2$. This means that for each possible pair of nodes, an edge is added with a probability of $0.2$. This leads to a sparse network, where most nodes are connected to only a few other nodes. The graph generated by this process represents the interaction structure of the network, where each edge signifies that the first state $x_i$ of node $i$ is influenced by the third state $z_j$ of node $j$ if an edge exists between them. Fig. \ref{fig:graph} shows the interconnection structure of the networked  system of chaotic attractors.
\begin{figure}[t!]
    \centering
    \includegraphics[width=0.48\linewidth]{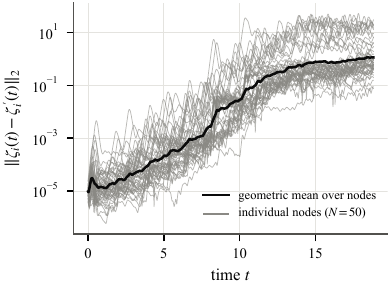}
    \hfill
    \includegraphics[width=0.48\linewidth]{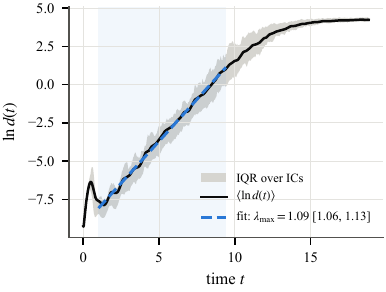}
    \caption{(Left) Divergence of nearby trajectories: separation of the state of each node between a trajectory of the dataset and its replica started from an initial condition perturbed by $10^{-6}$, with the geometric mean over the $50$ nodes. After the exponential growth phase, the nodes saturate at different levels, reflecting their heterogeneous behavior, e.g., the lobe on which each node settles during the transient. (Right) Largest Lyapunov exponent estimation: ensemble-averaged logarithmic separation of $100$ trajectory pairs (inter-quartile range shaded) and least-squares fit over the growth phase (highlighted).}
    \label{fig:divergence}
    \centering
    \includegraphics[width=0.7\linewidth]{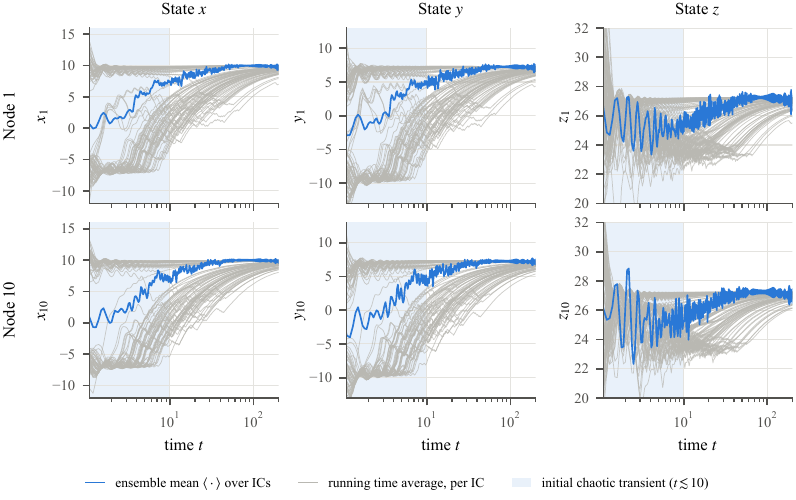}
    \caption{Ergodicity test for nodes $1$ and $10$ of the true networked system (Erdős–Rényi graph), with all $M=100$ initial conditions integrated up to $t=200$. Gray: running time average of each state, e.g., $\bar{x}_i^{(s)}(t)=\frac{1}{t-1}\int_1^t {x_i^{(s)}(\tau)}\,d\tau$, for each initial condition $s$; blue: ensemble mean, e.g., $\langle x_i(t)\rangle$, over the initial conditions; shaded: initial chaotic transient. During the transient, the time averages split according to the lobe on which the node settles; at long times, they all approach the same values as the ensemble mean. }
    \label{fig:ergodicity}
    \vspace{-0.5 cm}
\end{figure}
\begin{figure}[t!]
    \centering
    \includegraphics[width=\linewidth]{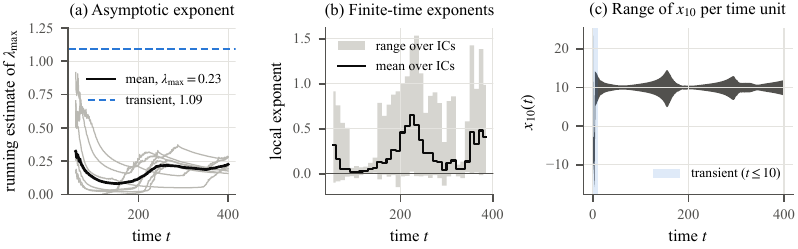}
    \caption{Post-transient dynamics of the true networked system (Erdős–Rényi graph). (a) Running estimate of the asymptotic largest Lyapunov exponent after a burn-in of $50$ time units, for $8$ test initial conditions (gray) and their mean (black, $\lambda_{\max}=0.23$), compared with the exponent of the initial chaotic transient (dashed, $1.09$). (b) Finite-time exponents over blocks of $10$ time units (mean and range over initial conditions): close to zero in the quiet phases and large during the intermittent bursts. (c) Range of $x_{10}$ along one trajectory: the broad chaotic transient ($t\le 10$, shaded) is followed by quiet phases near the displaced equilibrium ($x_i\approx 10$) and intermittent bursts.}
    \label{fig:regimes}
    \vspace{-0.4 cm}
\end{figure}
\subsection*{Data Generation and Analysis of the Chaotic Structure}

The chaotic NDS dataset has been generated for $M=100$ number of different initial conditions resulting into $M$ different sets of state trajectories. Each trajectory consists of $T$ time steps. Therefore, the feature of each node (time-varying features representing the Lorenz state variables) is then given by, $
X_i = \begin{bmatrix} x_i , y_i , z_i \end{bmatrix}^\top \in {\mathbb{R}^{3 \times T}}, i=1,2,\dots,N,$ with $M$ numbers of realizations.  We consider the standard parameters for the different Lorenz nodes with $\sigma, \beta, \rho = [10.0, 8/3, 28.0]$. Fig.~\ref{fig:traj} shows the phase-space trajectories of six nodes for one initial condition of the dataset over the stored window $t\le 10$. After a first large excursion from the initial state, some nodes (e.g., nodes $1$ and $30$) settle within $t\approx 1$ onto one lobe, around which they oscillate, whereas others keep switching between the two lobes during the transient (e.g., nodes $2$, $4$, and $10$) or spend most of it on the opposite lobe (node $16$). To check the diverging chaotic behavior of the trajectories with subtle change in initial conditions we run two different sets of experiments with slight random perturbations in the initial conditions. We then compute the distance between each node's state trajectories for these two different initial conditions. Fig. \ref{fig:divergence} shows the chaotic behavior for the system of nodes as the divergence of trajectories due to perturbation in initial conditions keeps on growing. To quantify it, each of the $M=100$ initial conditions is paired with a trajectory of the same system initialized with a perturbation of $10^{-6}$ (relative to the standard deviation of each state), and the largest Lyapunov exponent is estimated from the slope of the logarithmic separation $\langle \ln d(t) \rangle$, averaged over the $100$ pairs, over its linear growth phase  before saturation, as shown in Fig. \ref{fig:divergence} (right). This gives $\lambda_{\max} = 1.09$ ($95\%$ bootstrap confidence interval $[1.06, 1.13]$), i.e., a Lyapunov time $T_\lambda = 1/\lambda_{\max} \approx {0.92}$ time units. This value characterizes the initial chaotic transient: starting from initial conditions spread over $[-10,10]^3$, the nodes first evolve as strongly chaotic, nearly independent Lorenz systems that visit both lobes. During the initial transient, the chaotic structure of the networked system is preserved, but the butterfly structure of the individual attractors is dispersed: depending on the initial condition, a node either visits both lobes or remains on one. Subsequently, we examine the ergodic properties of the nodes. For each of the $M=100$ initial conditions, integrated up to $t=200$, the running time average $\bar{x}_i^{(s)}(t)$ of node $i$ is compared with the ensemble mean $\langle x_i(t)\rangle$ over the initial conditions (Fig.~\ref{fig:ergodicity}). During the initial transient, the time averages depend on the initial condition, and they tend to cluster, i.e., they remain initial-condition dependent on this time scale. At longer times, all time averages approach the same value as the ensemble mean: over $50\le t<200$, and every initial condition gives $(\bar{x}_i,\bar{y}_i,\bar{z}_i)\approx(9.9,7.2,27.1)$. The long-time statistics are therefore independent of the initial condition but, unlike those of an isolated Lorenz system, concentrated on a single, displaced lobe. This convergence provides numerical evidence of ergodic-like behavior at long times. Over longer times, the mean-$z$ coupling, which acts on $\dot{x}_i$ as a forcing, draws the network toward a displaced equilibrium region. The network enters an intermittent regime of long quiet phases near this region, interrupted by chaotic bursts. The asymptotic largest Lyapunov exponent, computed with the standard renormalization (Benettin \cite{benettin1980lyapunov}) method over $50\le t\le 400$, is positive but much smaller, $0.23\pm0.05$, with finite-time values ranging from $\sim0.04$ in quiet phases to $\sim0.5$ during bursts (Fig.~\ref{fig:regimes}). This estimate requires a longer horizon than the ergodicity test ($t\le 400$ instead of $t\le 200$): because of the intermittent bursts, the running exponent converges slowly and is still $0.12\pm0.09$ over $50\le t\le 200$, whereas the time averages of the states in Fig.~\ref{fig:ergodicity} have already converged by then. The networked system therefore exhibits two dynamical regimes: a strongly chaotic transient and a weakly chaotic, intermittent long-time regime.  This showcases the complex interaction structures between the nodes, as interactions of different regions of attractions can lead to a non-uniform state-space behavior along with the chaotic characteristics.

\section{Graph Neural Flow-Map Learning: Formulation, Training, and Regime-Wise Evaluation}
This section develops the learning and evaluation framework used to answer RQ2. It focuses on the learned map that (i) acts on the instantaneous network state and respects the interaction graph, (ii) remains bounded when iterated on its own predictions, and (iii) reproduces both the short-term predictability and the state statistics of each of the dynamical regimes identified in Section 2. Within this framework, different message-passing architectures are used as controlled variations of the learned operator, which share the formulation, the training, and the evaluation and differ only in how a node aggregates the states of its neighbors.

\subsection*{Graph neural flow-map formulation}
For the network of $N$ interacting chaotic subsystems, let $A \in \mathbb{R}^{N\times N}$ denote the (weighted) adjacency matrix describing the communication or coupling topology. The network evolution is described compactly by the nonlinear flow:
$
    \dot{\zeta}(t) = f^{A}\!\big(\zeta(t)\big),
\zeta(0) \sim \mathcal{D},
$
where
$\zeta(t) = [\zeta_1(t)^\top,\dots,\zeta_N(t)^\top]^\top \in \mathbb{R}^{Nd}$ denotes the concatenated state vector of all nodal states, with $d=3$ for the Lorenz system. The associated \emph{flow operator} $
\phi^{A}_{t,t_0} : {\mathbb{R}^{Nd} \to \mathbb{R}^{Nd}} $
maps an initial state at $t_0$ to the state at $t$:
\begin{align}
    \zeta(t) = \phi^{A}_{t,t_0}({\zeta_0})
      = \zeta_0 + \int_{t_0}^{t} f^{A}\!\big(\phi^{A}_{s,t_0}(\zeta_0)\big)\, ds.
\end{align}

Sampling at $t_k = t_0 + k\Delta t$ gives the discrete-time map
$\zeta_{t_{k+1}} = \Phi^{A}_{\Delta t}(\zeta_{t_k})$, where $\Phi^{A}_{\Delta t}$ is the one-step
map of the network. Since the network state $\zeta_{t_k} \in \mathbb{R}^{3N}$ fully determines
$\zeta_{t_{k+1}}$, the map can be learned from the state pairs $(\zeta_{t_k}, \zeta_{t_{k+1}})$ of the
training trajectories. We approximate it by a GNN operator acting on the nodal states, with input features
$h_i^{0} = \tilde{\zeta}_i(t_k) \in \mathbb{R}^3$. Since the model acts on rescaled states, it approximates the rescaled one-step map $\widetilde{\Phi}^{A}_{\Delta t} = \mathcal{T}\circ\Phi^{A}_{\Delta t}\circ\mathcal{T}^{-1}$, where $\mathcal{T}$ is the per-state rescaling defined below, applied to every node; in dynamical evolution form,
\begin{align}
    {\widehat{\widetilde{\Phi}}{}^{A}_{\Delta t}(\tilde{\zeta}) = \tilde{\zeta} + (I_N \otimes S)\,
    \mathcal{G}_{\theta}(\tilde{\zeta}, A) \approx \widetilde{\Phi}^{A}_{\Delta t}(\tilde{\zeta}),}
    \label{eq:residual_map}
\end{align}
where $\tilde{\zeta}$ is the rescaled state: each variable is shifted by its mean and divided by its standard deviation, $\tilde{x}_i = (x_i - \mu_x)/\sigma_x$, and likewise for $y_i$ and $z_i$ (i.e., $\tilde{\zeta}=\mathcal{T}(\zeta)$), with $\mu$ and $\sigma$ computed over all nodes and time steps of the training trajectories only, so that $x$, $y$, and $z$ enter on a comparable scale; and
$S=\mathrm{diag}(s_x,s_y,s_z)$ is a fixed diagonal matrix of the standard deviations of the
one-step increments of the rescaled states over the training trajectories, so that $\mathcal{G}_{\theta}$ predicts the normalized one-step increment of
every node. Forecasts are obtained by iterating $\widehat{\widetilde{\Phi}}{}^{A}_{\Delta t}$ and mapping back to physical states with $\mathcal{T}^{-1}$. The models are evaluated in a fully \emph{autoregressive} setting; starting from the rescaled true network state $\tilde{\zeta}_{t_0}$ of a test trajectory, \eqref{eq:residual_map} is iterated autoregressively for $H$ steps, each prediction used as the input of the next step, with no access to ground-truth states after $t_0$. Because nearby trajectories of a chaotic system separate exponentially, small perturbations and model-induced errors can be exponentially amplified by the underlying chaotic dynamics, with the largest Lyapunov exponent characterizing the dominant sensitivity to infinitesimal perturbations, so point-to-point agreement with the ground truth is only meaningful over a few Lyapunov times. We therefore assess short-term accuracy through the valid prediction time, and the reproduction of the phase-space statistics by comparing the distributions of states visited by the rollouts of the predictive model and by the true system in the two dynamical regimes (the transient phase, and the onset portion of the intermittent phase).

\subsection*{Message-passing architectures and multi-step training}
Subsequently, GNN works with node level feature aggregation and propagation. Let us compactly denote the node features (dynamic states) by $h_i$ for the $i-$th agent. Graph neural modeling performs two main operations, message passing with a node's neighbors and utilize the message function $\psi(.)$ to generate the message from the $l-$th layer. Subsequently these messages are aggregated using the $\mathcal{AGG}(.)$ function, and then finally compute the node embedding of the $i-$th agent for the $(l+1)-$th layer using the update function $\phi(.)$. The compact mathematical form is given as:
\begin{align}
    h_i^{l+1} = \phi^l(h_i^l, \mathcal{AGG}_{j \in \mathcal{N}_i}{\psi^l}(h_i^l,h_j^l, e_{ij}^l )).
\end{align}
\begin{figure}[t!]
    \centering
    \includegraphics[width=\linewidth]{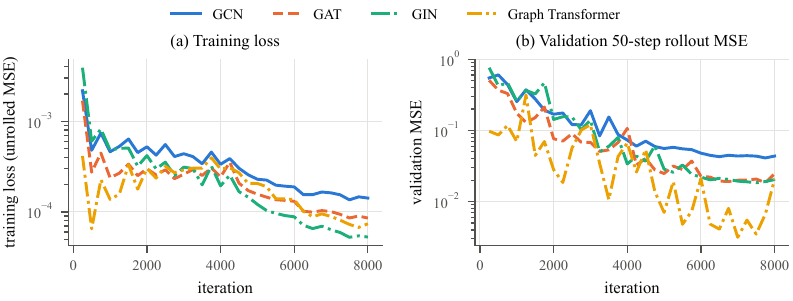}
    \caption{Training of the autoregressive GNNs on the chaotic NDS. (a) Unrolled multi-step training loss; (b) Mean squared error of $50$-step autoregressive rollouts on the validation trajectories, used for model selection.}
    \label{fig:gnn_training}
    \vspace{-0.3 cm}
\end{figure}
\begin{table}[h!]
\centering
\small
\begin{tabular}{|c|l|}
\hline
\textbf{Model} & \textbf{Update Equation} \\ \hline
GCN (Graph Convolutional Network) &
$\displaystyle h^{(l+1)}_i = \sigma\!\left( \sum_{j \in \mathcal{N}(i) \cup i} \frac{1}{\sqrt{d_id_j}}W^{(l)}h_j^{(l)} \right)$ \\ \hline

GAT (Graph Attention Network) &
${\displaystyle h_i^{(l+1)} = \sigma\!\left( \sum_{j \in \mathcal{N}(i) \cup \{i\}} \alpha_{ij}^{(l)} W^{(l)} h_j^{(l)} \right),}$ \\ & ${\alpha_{ij}^{(l)} = \text{softmax}_{j \in \mathcal{N}(i) \cup \{i\}}\left( \text{LeakyReLU}\left( a^\top [W^{(l)}h_i^{(l)} \| W^{(l)}h_j^{(l)}] \right) \right)}$ \\ \hline

GIN (Graph Isomorphism Network) &
$\displaystyle h_i^{(l+1)} = \text{MLP}^{(l)}\!\left( (1+\epsilon^{(l)})h_i^{(l)} + \sum_{j \in \mathcal{N}(i)} h_j^{(l)} \right)$ \\ \hline

Graph Transformer &
${\displaystyle h_i^{(l+1)} = W_R^{(l)} h_i^{(l)} + \sum_{j \in \mathcal{N}(i)} \alpha_{ij}^{(l)} W_V^{(l)} h_j^{(l)}}$ \\ &
${\alpha_{ij}^{(l)} = \text{softmax}_{j \in \mathcal{N}(i)} \left(
\frac{(W_Q^{(l)} h_i^{(l)})^\top (W_K^{(l)} h_j^{(l)})}{\sqrt{d}}
\right)}
$ \\ \hline
\end{tabular}
\caption{Graph neural network models with main update equations}
\label{gnn_table}
\end{table}

\begin{table}[b!]
\centering
\small
\begin{tabular}{|l|p{0.62\linewidth}|}
\hline
\textbf{Parameter / Hyperparameter} & \textbf{Value (Description)} \\ \hline
\texttt{num\_nodes} & $50$ (nodes per graph, Erdős–Rényi connectivity, undirected) \\ \hline
\texttt{input / output dim} & $3$ (rescaled $[\tilde{x}_i,\tilde{y}_i,\tilde{z}_i]$ in; scaled increment out, Eq.~\eqref{eq:residual_map}) \\ \hline
\texttt{hidden\_dim} & $256$ (latent embedding dimension, all models) \\ \hline
\texttt{Graph layers} & $3$ with skip connections; GAT: $8$ heads, GT: $4$ heads \\ \hline
\texttt{BatchNorm layers} & $2$ (after first and second graph layers) \\ \hline
\texttt{Optimizer} & Adam ($\text{lr} = 10^{-3}$, cosine decay to $10^{-5}$), grad.\ norm clip $1.0$ \\ \hline
\texttt{Loss function} & MSE over a $K$-step autoregressive unroll, $K$: $1 \rightarrow 8$ (curriculum) \\ \hline
\texttt{Batch size} & $32$ windows (trajectory, start time) per step \\ \hline
\texttt{Iterations} & $8000$; checkpoint with lowest $50$-step validation rollout MSE \\ \hline
\texttt{Train / Val / Test split} & $60$ / $20$ / $20$ initial conditions (fixed seed, shared by all models) \\ \hline
\texttt{Rollout horizon} & $H=5000$ steps ($\approx 55\,T_\lambda$); statistics over steps $100$--$1000$ (transient) and $1000$--$5000$ (post-transient) \\ \hline
\texttt{Evaluation metrics} & SWD, MMD$^2$, JSD, $W_1$, $\lambda_{\max}$, VPT \\ \hline
\end{tabular}
\caption{Parameters and hyperparameters of the autoregressive GNN models (common to all architectures unless stated)}
\label{tab:params}
\vspace{-0.5 cm}
\end{table}

We perform different set of graph neural models to test the learning capability with state data generated from the networked chaotic attractors. We summarize the graph models in Table  \ref{gnn_table} with implementations performed using \texttt{pytorch geometric} \cite{fey2019fast}. Graph convolution network (GCN) \cite{kipf2016semi}  utilizes normalized aggregation of neighbour features based on graph Laplacian, where, $d_i$ denotes the degree of node $i$ including self-loops,
$W^{(l)}$ is the weight matrix of the $l-$th layer, and $\sigma(\cdot)$ is a non-linear activation. Graph attention network (GAT) \cite{velivckovic2017graph} introduces a learnable attention mechanism ($\alpha_{ij}^{(l)}$) that emphasizes influential connections with neighbours. Multiple attention heads are often used to stabilize training and enhance representational power. Graph isomorphism network (GIN) \cite{xu2018powerful} employs injective operation to increase the expressive power, where $\epsilon^{(l)}$ is a learnable or fixed scalar controlling the node’s self-weight.
The sum aggregator allows GIN to distinguish graph structures that other GNNs may treat identically. Graph Transformer (GT) \cite{yun2019graph, dwivedi2020generalization} employs multi-head, query--key--value attention over graph neighborhoods, allowing the model to adaptively weight neighboring node features; $W_Q^{(l)}$, $W_K^{(l)}$, and $W_V^{(l)}$ are the query, key, and value projections, $W_R^{(l)}$ is a learned transform of the node's own features, and $d$ is the key dimension. Stacking multiple graph transformer layers enables information propagation beyond immediate neighbors. All four architectures share the same input projection, three graph layers with skip connections around each layer, and output projection; only the graph layer differs (Supplementary Materials). To keep autoregressive rollouts of the learned map bounded and accurate, training uses a multi-step mean squared error. For a mini-batch $\mathcal{B}$ of windows starting at $\tilde{\zeta}_{t_k}$, the model is iterated $K$ times from the true state and penalized at every step in rescaled coordinates:
\begin{align}
{\mathcal{L} = \frac{1}{K|\mathcal{B}|N} \sum_{\mathcal{B}} \sum_{m=1}^{K} \sum_{i=1}^{N} \big\| \tilde{\zeta}_{i,t_{k+m}} - \widehat{\tilde{\zeta}}_{i,t_{k+m}} \big\|^2, \qquad \widehat{\tilde{\zeta}}_{t_{k+m}} = \widehat{\tilde{\zeta}}_{t_{k+m-1}} + (I_N \otimes S)\,\mathcal{G}_{\theta}\big(\widehat{\tilde{\zeta}}_{t_{k+m-1}}, A\big),\; \widehat{\tilde{\zeta}}_{t_k}=\tilde{\zeta}_{t_k},}
\end{align}
with gradients propagated through the unroll. The unroll length $K$ is increased linearly from $1$ (one-step teacher forcing) to $8$. The $M=100$ trajectories are split by initial condition into $60$ training, $20$ validation, and $20$ test trajectories, with the same split for all models. Table \ref{tab:params} lists the hyperparameters. Fig.~\ref{fig:gnn_training} shows the training behavior: the graph transformer reaches the lowest validation rollout error (though with larger fluctuations between checkpoints), followed by GAT and GIN, while the GCN converges to the highest error.

\begin{figure}[t!]
    \centering
    \includegraphics[width=\linewidth]{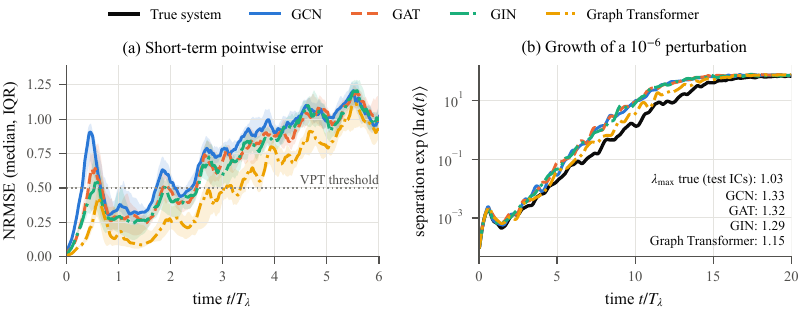}
    \caption{(a) Short-term pointwise error of the autoregressive rollouts (median and inter-quartile range over $20$ test initial conditions) versus time in units of the Lyapunov time $T_\lambda$; the dotted line is the threshold defining the valid prediction time. (b) Separation between rollouts started from initial conditions $10^{-6}$ apart (geometric mean $\exp \langle \ln d(t) \rangle$ over the test initial conditions), for the true system and each learned model; the slope of the growth phase gives $\lambda_{\max}$. Time is in units of the Lyapunov time of the true system, $T_\lambda = 1/\lambda_{\max} \approx {0.92}$, with $\lambda_{\max}=1.09$ estimated over all $100$ initial conditions of the dataset (Section 2); the values listed in (b), including the true system ($1.03$) are estimated with the same procedure over the $20$ test initial conditions only.}
    \label{fig:error_growth}
    \vspace{-0.3 cm}
\end{figure}

\begin{figure}[t!]
    \centering
    \includegraphics[width=0.9\linewidth]{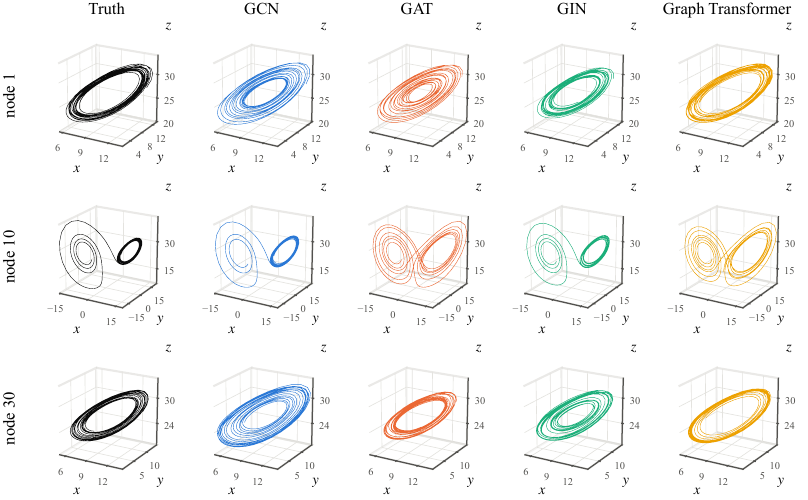}
    \\[4pt]
    \includegraphics[width=0.9\linewidth]{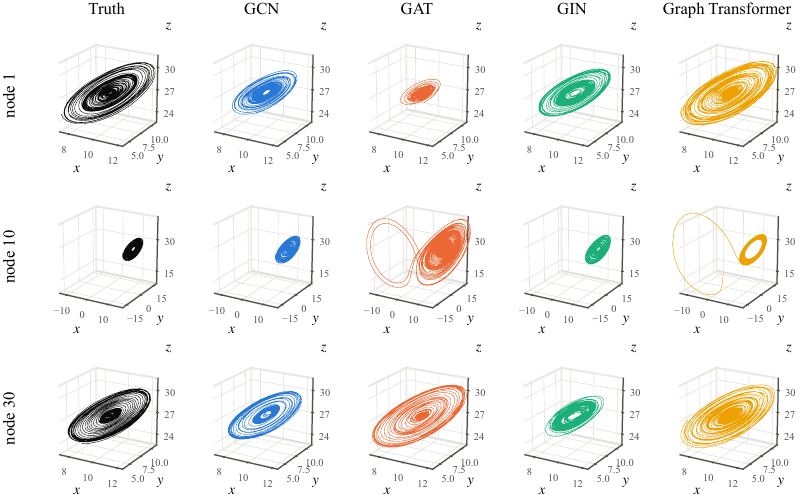}
    \caption{Phase portraits $(x_i, y_i, z_i)$ of nodes $1$, $10$, and $30$ for one test initial condition: ground truth and autoregressive rollouts of each GNN. Top: initial chaotic transient (rollout steps $100$--$1000$, $t\approx 1$--$10$). Bottom: extended post-transient window (steps $1000$--$5000$). Axes are shared within each row of each panel.}
    \label{fig:portraits}
    \vspace{-0.4 cm}
\end{figure}

\begin{figure}[t!]
    \centering
    \includegraphics[width=0.9\linewidth]{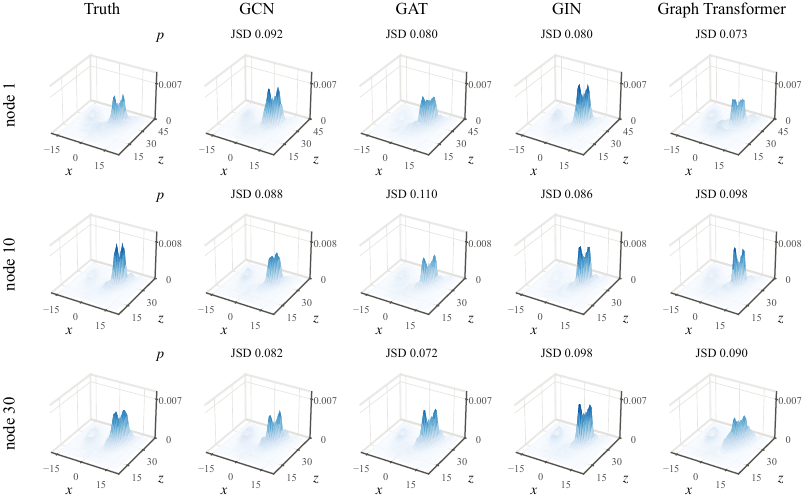}
    \\[4pt]
    \includegraphics[width=0.9\linewidth]{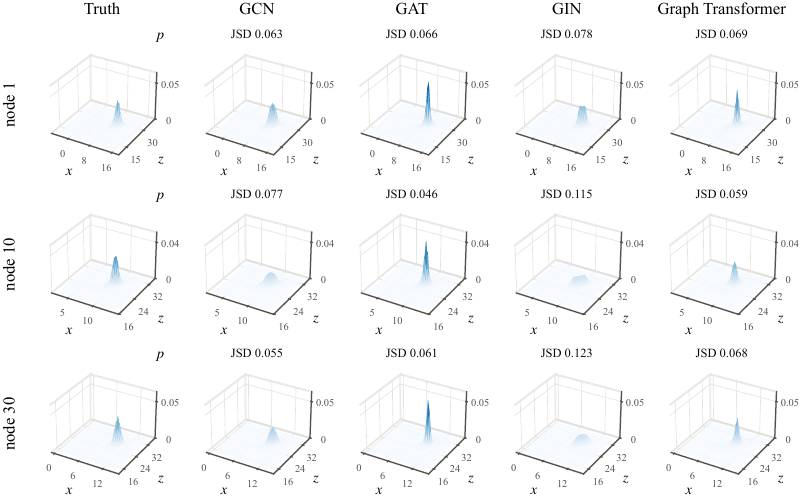}
    \caption{Occupancy densities in the $x$--$z$ plane for nodes $1$, $10$, and $30$, pooled over all test initial conditions. Top: initial chaotic transient (rollout steps $100$--$1000$), with broad distributions that include the opposite lobe. Bottom: post-transient regime (steps $1000$--$5000$), with distributions concentrated near the displaced equilibrium. The height is the probability mass per bin (shared scale within each row); each model panel reports the Jensen--Shannon divergence to the ground truth. The $x$--$y$ and $y$--$z$ projections are in the Supplementary Materials.}
    \label{fig:occupancy}
    \vspace{-0.4 cm}
\end{figure}

\subsection*{Regime-wise evaluation}
For each of the $20$ test initial conditions, every model is rolled out autoregressively for $H=5000$ steps ($\Delta t \approx 0.01$, i.e., $t \le 50$ or $\approx 55\,T_\lambda$) from the true network state at $t_0=0$. This is a demanding test of generalization as the models are trained only on windows of at most $9$ steps taken from transient trajectories of $1000$ steps ($t\le 10$), so the $5000$-step rollouts extend five times beyond the length of any training trajectory without any correction from the ground truth after $t_0$. Ground truth beyond the stored $T=1000$ steps is obtained by integrating \eqref{eq:dyn_node}--\eqref{eq:influence} with the same scheme used for data generation, which reproduces the stored one-step transitions. The post-transient evaluation window contains the onset of the weakly chaotic regime; it is not intended to represent a strictly asymptotic invariant distribution. We use the following measures. 1) \emph{Valid prediction time} (VPT): the first time at which the normalized RMSE over all nodes and states (in rescaled units $\tilde{\zeta}$) exceeds $0.5$, reported in units of the Lyapunov time $T_\lambda = 1/\bar{\lambda} \approx {0.92}$, with $\bar{\lambda}=1.09$ the largest Lyapunov exponent of the initial chaotic transient of the true system (Section 2). 2) \emph{Phase-space distribution distances} between the predictive rollout and the ground truth, computed for each node and test trajectory in two windows that correspond to the two regimes of Section 2: the sliced Wasserstein distance (SWD) and the squared maximum mean discrepancy (MMD$^2$, Gaussian kernel) between the 3-D point clouds of rescaled states, the Jensen--Shannon divergence (JSD) between 3-D occupancy histograms, the $1$-Wasserstein distance $W_1$ between the marginals of $x_i$, $y_i$, and $z_i$ (physical units, averaged over the three states). 3) The finite-time \emph{largest Lyapunov exponent} $\lambda_{\max}$ of the learned map over the initial transient, estimated from pairs of rollouts started $10^{-6}$ apart with the same ensemble estimator as for the true system in Section 2, and compared with the true system over the same test initial conditions. The distribution distances are used to compare the models with each other: a lower value means a rollout distribution closer to that of the true system. Formal definitions, numerical settings, and the interpretation of each measure are given in the Supplementary Materials.

\subsection*{Results on the Erdős–Rényi network}

\begin{table}[t!]
\centering
\scriptsize
\setlength{\tabcolsep}{3pt}
\begin{tabular}{lcccccc}
\hline
\textbf{Model} & \textbf{SWD} & \textbf{MMD$^2$} & \textbf{JSD} & \textbf{$W_1$} & \textbf{$\lambda_{\max}$} & \textbf{VPT ($T_\lambda$)} \\
\hline
\multicolumn{7}{l}{\textit{Initial chaotic transient (steps $100$--$1000$, $t\approx 1$--$10$)}} \\
GCN & 0.207$\pm$0.025 & 0.050$\pm$0.010 & 0.277$\pm$0.031 & 1.65$\pm$0.20 & 1.33 [1.21, 1.45] & 0.42$\pm$0.33 \\
GAT & 0.187$\pm$0.023 & 0.045$\pm$0.015 & 0.264$\pm$0.028 & 1.50$\pm$0.18 & 1.32 [1.22, 1.44] & 0.76$\pm$0.74 \\
GIN & 0.188$\pm$0.032 & 0.039$\pm$0.015 & 0.252$\pm$0.038 & 1.50$\pm$0.26 & 1.29 [1.20, 1.41] & 1.13$\pm$0.93 \\
Graph Transformer & \textbf{0.168}$\pm$0.025 & \textbf{0.029}$\pm$0.009 & \textbf{0.223}$\pm$0.031 & \textbf{1.33}$\pm$0.20 & \textbf{1.15} [1.07, 1.25] & \textbf{1.65}$\pm$1.09 \\
\hline
\multicolumn{7}{l}{\textit{Post-transient regime (steps $1000$--$5000$, $t\approx 10$--$50$)}} \\
GCN & 0.195$\pm$0.044 & 0.094$\pm$0.024 & 0.205$\pm$0.043 & 1.56$\pm$0.35 & -- & -- \\
GAT & \textbf{0.180}$\pm$0.024 & \textbf{0.068}$\pm$0.013 & \textbf{0.183}$\pm$0.027 & \textbf{1.44}$\pm$0.19 & -- & -- \\
GIN & 0.196$\pm$0.028 & 0.098$\pm$0.016 & 0.216$\pm$0.026 & 1.57$\pm$0.22 & -- & -- \\
Graph Transformer & 0.209$\pm$0.047 & 0.100$\pm$0.024 & 0.231$\pm$0.049 & 1.68$\pm$0.38 & -- & -- \\
\hline
True system (test ICs) & -- & -- & -- & -- & 1.03 [0.93, 1.15] & -- \\
\hline
\end{tabular}
\caption{Autoregressive rollout accuracy of the GNN architectures on the networked chaotic attractor (Erd\H{o}s--R\'enyi graph). Distribution distances between the rollouts and the ground truth are computed per node in the two dynamical regimes of Section 2, the initial chaotic transient and the post-transient regime, averaged over the $50$ nodes, and reported as mean $\pm$ std over $20$ test initial conditions. The last row gives the transient Lyapunov exponent of the true system estimated over the same $20$ test initial conditions as the graph models, which is the reference for comparing the learned maps; over all $100$ initial conditions of the dataset, the estimate is $\lambda_{\max}=1.09$ (Section 2), which defines $T_\lambda$.}
\label{tab:gnn_performance}
\vspace{-0.5 cm}
\end{table}
Because the four models share the formulation, the training, and the evaluation, the differences reported below reflect the effect of the message-passing architecture on the learned dynamics. Table \ref{tab:gnn_performance} summarizes the metrics, averaged over the $50$ nodes for each test trajectory and then over the $20$ test trajectories. None of the $80$ rollouts diverged over the $5000$-step horizon, so the learned one-step maps of all architectures produce bounded autoregressive rollouts over the evaluated horizon, even though this horizon is five times longer than the training trajectories and much longer than the training unrolls. In the short term, the graph transformer tracks the true trajectories the longest, with a VPT of $1.65$ Lyapunov times, followed by GIN, GAT, and GCN, as also seen from the error growth in Fig.~\ref{fig:error_growth}(a). After the transient, all four models reproduce its geometry: as in the ground truth, the nodes mostly occupy a single displaced lobe with occasional excursions toward the second lobe instead of the symmetric two-lobe structure of an isolated Lorenz system (Figs.~\ref{fig:portraits} and \ref{fig:occupancy}, bottom panels). During the initial chaotic transient (Table \ref{tab:gnn_performance}, upper block; Figs.~\ref{fig:portraits} and \ref{fig:occupancy}, top panels), the distribution distances follow the same ranking as the short-term error: the graph transformer is closest to the true distribution on all measures and GCN is the furthest, and all models reproduce the broad, two-lobed or one-lobed transient distributions. In the post-transient regime, the ranking changes. GAT is closest to the true post-transient statistics on all distribution measures, whereas GCN and GIN are comparable, and the graph transformer is the furthest. The post-transient occupancy densities (Fig.~\ref{fig:occupancy}, bottom) show how they deviate: GAT concentrates slightly more probability in the core of the attractor, GIN and GCN spread it more broadly for nodes $10$ and $30$, and the graph transformer is closest in shape on node $10$. For node $10$ during post-transient, the GAT and GT rollouts also visit the opposite lobe within the window where the true trajectory remains on one lobe (Fig.~\ref{fig:portraits}, bottom). Over the transient, all learned maps are chaotic, but they separate nearby states faster than the true system: $\lambda_{\max} = 1.15$ $[1.07, 1.25]$ for the graph transformer, $1.29$ for GIN, $1.32$ for GAT, and $1.33$ for GCN, against $1.03$ $[0.93, 1.15]$ for the true system over the same test initial conditions (Fig.~\ref{fig:error_growth}(b)). Only the graph transformer's confidence interval overlaps that of the true system, which is consistent with its longest valid prediction time.

Overall, the attention-based models are the strongest under autoregressive evaluation, but with complementary strengths: multi-head attention over the graph neighborhoods gives the graph transformer the most accurate one-step map, the most faithful rate of error growth ($\lambda_{\max}$), hence the longest valid prediction time, and the most faithful distributions during the chaotic transient, while GAT best reproduces the post-transient distribution. Accuracy in the regime covered by the training data therefore does not carry over to the post-transient regime, which the models reach only by extrapolation.

\section{Effect of the Interaction Topology}
\label{sec:topology}

\begin{figure}[t!]
    \centering
    \includegraphics[width=\linewidth]{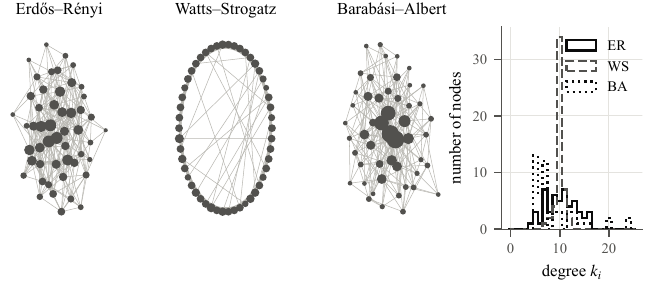}
    \caption{Interaction graphs used in the topology study ($N=50$): Erdős–Rényi ($p=0.2$), Watts–Strogatz ($k=10$, rewiring probability $0.1$), and Barabási–Albert ($m=5$); node size grows with degree. Right: degree distributions.}
    \label{fig:topology_graphs}
    \vspace{-0.3 cm}
\end{figure}

The interaction topology affects the considered NDS learning problem by shaping the collective dynamics of the underlying actual network which are only seen in time-series data, and also dictates the structure over which the GNN operators propagate information. Therefore, varying the topology tests both how the networked chaotic behavior of Section 2 depends on the graph, and whether the conclusions on the learned operators are specific to the Erdős–Rényi (ER) graph. We repeat the experiments on two other classical random-graph models with the same number of nodes and a comparable mean degree, so that the interaction structure is the only change. The \emph{Watts–Strogatz} (WS) small-world graph starts from a ring in which each node is connected to its $k=10$ nearest neighbors and rewires each edge with probability $0.1$; it has $250$ edges, and an almost uniform degree. The \emph{Barabási–Albert} (BA) scale-free graph is grown by preferential attachment with $m=5$ edges per new node; it has $225$ edges and a heterogeneous degree distribution with hubs of degree up to $24$. For comparison, the ER graph has $256$ edges, and degrees $4$--$16$ (Fig.~\ref{fig:topology_graphs}). The node dynamics and coupling \eqref{eq:dyn_node}--\eqref{eq:influence}, the distribution of initial conditions, the number of trajectories ($M=100$), the time grid, the GNN architectures, the training procedure, and the evaluation are identical to Section 3.

\begin{figure}[t!]
    \centering
    \includegraphics[width=\linewidth]{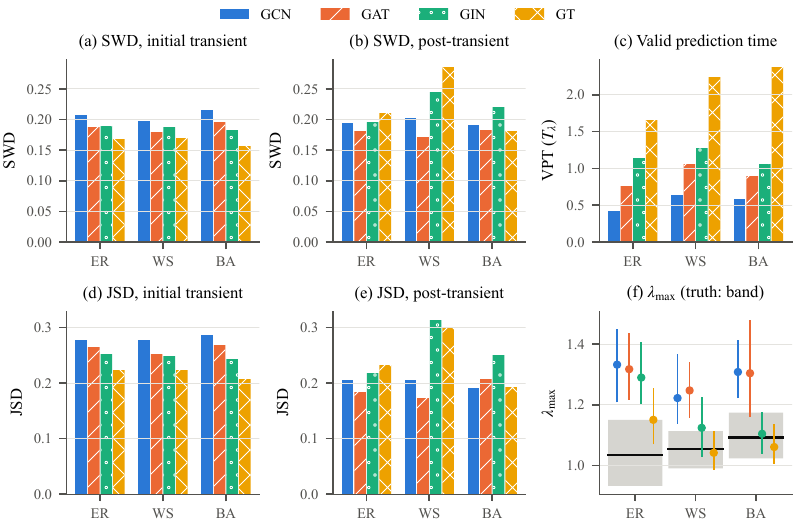}
    \caption{Autoregressive rollout accuracy of the four GNNs across interaction topologies. (a, b) Sliced Wasserstein distance and (d, e) Jensen--Shannon divergence between the state distributions of the rollouts and of the true system, during the initial chaotic transient (rollout steps $100$--$1000$) and in the post-transient regime (steps $1000$--$5000$); mean over $20$ test initial conditions, lower is better, same scale for the two regimes of each metric. (c) Valid prediction time in units of the transient Lyapunov time $T_\lambda$ of the respective true system. (f) Largest Lyapunov exponent of the learned maps over the initial transient with $95\%$ confidence intervals; the black line and gray band are the true system over the same test initial conditions.}

    \label{fig:topology_summary}
    \vspace{-0.3 cm}
\end{figure}

\begin{table}[t!]
\centering
\scriptsize
\setlength{\tabcolsep}{3pt}
\begin{tabular}{llcccccc}
\hline
 & & \multicolumn{2}{c}{\textbf{Initial transient}} & \multicolumn{2}{c}{\textbf{Post-transient}} & & \\
\textbf{Graph} & \textbf{Model} & \textbf{SWD} & \textbf{JSD} & \textbf{SWD} & \textbf{JSD} & \textbf{$\lambda_{\max}$} & \textbf{VPT ($T_\lambda$)} \\
\hline
\multirow{5}{*}{ER} & GCN & 0.207$\pm$0.025 & 0.277$\pm$0.031 & 0.195$\pm$0.044 & 0.205$\pm$0.043 & 1.33 [1.21, 1.45] & 0.42$\pm$0.33 \\
 & GAT & 0.187$\pm$0.023 & 0.264$\pm$0.028 & \textbf{0.180}$\pm$0.024 & \textbf{0.183}$\pm$0.027 & 1.32 [1.22, 1.44] & 0.76$\pm$0.74 \\
 & GIN & 0.188$\pm$0.032 & 0.252$\pm$0.038 & 0.196$\pm$0.028 & 0.216$\pm$0.026 & 1.29 [1.20, 1.41] & 1.13$\pm$0.93 \\
 & GT & \textbf{0.168}$\pm$0.025 & \textbf{0.223}$\pm$0.031 & 0.209$\pm$0.047 & 0.231$\pm$0.049 & \textbf{1.15} [1.07, 1.25] & \textbf{1.65}$\pm$1.09 \\
 & \textit{true system (test ICs)} & -- & -- & -- & -- & 1.03 [0.93, 1.15] & -- \\
\hline
\multirow{5}{*}{WS} & GCN & 0.197$\pm$0.029 & 0.277$\pm$0.035 & 0.202$\pm$0.037 & 0.205$\pm$0.038 & 1.22 [1.14, 1.37] & 0.64$\pm$0.55 \\
 & GAT & 0.178$\pm$0.025 & 0.251$\pm$0.025 & \textbf{0.170}$\pm$0.025 & \textbf{0.172}$\pm$0.027 & 1.25 [1.16, 1.34] & 1.06$\pm$0.76 \\
 & GIN & 0.186$\pm$0.030 & 0.248$\pm$0.029 & 0.245$\pm$0.029 & 0.313$\pm$0.038 & 1.12 [1.03, 1.23] & 1.27$\pm$1.01 \\
 & GT & \textbf{0.169}$\pm$0.022 & \textbf{0.223}$\pm$0.021 & 0.284$\pm$0.039 & 0.301$\pm$0.038 & \textbf{1.04} [0.99, 1.12] & \textbf{2.24}$\pm$0.67 \\
 & \textit{true system (test ICs)} & -- & -- & -- & -- & 1.06 [0.99, 1.11] & -- \\
\hline
\multirow{5}{*}{BA} & GCN & 0.215$\pm$0.028 & 0.286$\pm$0.028 & 0.191$\pm$0.020 & \textbf{0.192}$\pm$0.022 & 1.31 [1.22, 1.41] & 0.58$\pm$0.61 \\
 & GAT & 0.194$\pm$0.024 & 0.269$\pm$0.025 & 0.182$\pm$0.026 & 0.206$\pm$0.033 & 1.30 [1.16, 1.48] & 0.88$\pm$0.87 \\
 & GIN & 0.182$\pm$0.029 & 0.242$\pm$0.032 & 0.221$\pm$0.032 & 0.249$\pm$0.038 & \textbf{1.10} [1.04, 1.18] & 1.05$\pm$0.88 \\
 & GT & \textbf{0.155}$\pm$0.026 & \textbf{0.206}$\pm$0.030 & \textbf{0.180}$\pm$0.033 & 0.192$\pm$0.036 & 1.06 [1.01, 1.14] & \textbf{2.37}$\pm$0.94 \\
 & \textit{true system (test ICs)} & -- & -- & -- & -- & 1.09 [1.02, 1.17] & -- \\
\hline
\end{tabular}
\caption{Autoregressive rollout accuracy across interaction topologies (Erd\H{o}s--R\'enyi, Watts--Strogatz, Barab\'asi--Albert). Same models, training, and evaluation as Table \ref{tab:gnn_performance}. SWD and JSD in the initial chaotic transient (rollout steps $100$--$1000$) and in the post-transient regime (steps $1000$--$5000$): mean $\pm$ std over $20$ test initial conditions (lower is better). $\lambda_{\max}$: finite-time exponent over the initial transient, ensemble estimate [95\% bootstrap CI]; the \textit{true system (test ICs)} rows give $\lambda_{\max}$ of the true system over the same $20$ test initial conditions as the models (the estimates over all $100$ initial conditions are given in the text). VPT in units of the transient Lyapunov time $T_\lambda$ of the respective true system. Best model per topology and column in bold.}
\label{tab:topology}
\vspace{-0.4 cm}
\end{table}

 The interaction topology hardly changes the initial chaotic transient: its largest Lyapunov exponent, estimated over all $100$ initial conditions as in Section 2, is $1.09$ $[1.06, 1.13]$ for ER, $1.08$ $[1.04, 1.11]$ for WS, and $1.09$ $[1.05, 1.12]$ for BA, and the state distributions over the evaluation windows are nearly identical. The long-time regime, however, depends on the topology: the asymptotic exponent is $0.23\pm0.05$ for ER and $0.19\pm0.06$ for BA, both of which show intermittent chaotic bursts, but only $0.05\pm0.03$ for the WS graph. Over the post-transient window (steps $1000$--$5000$, $t\approx 10$--$50$), every node on all three graphs eventually loses the two-lobe structure. The departure from the two-lobe structure is, however, not simultaneous: for some initial conditions, a few nodes remain in a delayed transient and keep switching between the lobes up to $t\approx 30$, before settling on the main lobe (e.g., node $10$ on the WS graph in Fig.~\ref{fig:topo_portraits_ws}, bottom).

 Table \ref{tab:topology} and Fig.~\ref{fig:topology_summary} summarize the results. All test rollouts remain bounded over the $5000$-step horizon. The short-term behavior is consistent across topologies: the graph transformer has the longest valid prediction time on every graph, and its largest Lyapunov exponent is the closest to that of the true system. GCN and GAT amplify perturbations too fast on all graphs ($\lambda_{\max}=1.22$--$1.33$), while GIN does so mainly on ER.  The accuracy of the post-transient statistics depends on the topology. GAT is closest to the true distribution on ER and WS, whereas on the scale-free BA graph the graph transformer, GCN, and GAT show similar performance. GIN degrades on WS and BA, and the graph transformer has its largest distribution distances on the WS graph.
 During the initial chaotic transient the graph transformer is closest to the true distribution on every graph, so the topology dependence of the selected message-passing architecture is confined to the post-transient regime. The advantage of the graph transformer in short-term prediction and in the rate of error growth is robust to the interaction structure. The faithfulness of the post-transient statistics, which is governed by rare transitions between the lobes of the attractor, varies with the topology, and no single architecture is best on all graphs. Since these transitions are not constrained by the short-horizon training loss and model selection, objectives that act directly on the long-term statistics are a natural next step.

\section{Concluding Remarks}

The study of networked chaotic attractors lies at the intersection of nonlinear dynamics and complex networks, where the coupling among individual chaotic oscillators can give rise to rich collective behaviors, such as the multi-regime dynamics discussed in the considered class of NDS. At the same time, recent advances in Graph Neural Networks (GNNs) provide a powerful framework for learning spatio-temporal dependencies directly from structured data. By applying GNN architectures to trajectory data generated from coupled chaotic systems, we assessed their ability to capture nonlinear interdependencies, learn dynamics over prescribed coupling structures, and reproduce system-level dynamical behavior. This paper, at the intersection of physics-based modeling and data-driven graph learning, intends to provide insights into both the representational limits of GNNs via a residual flow-map formulation and the dynamical complexity of chaotic networks. The coupled network exhibits a strongly chaotic initial transient followed by a weakly chaotic, intermittent regime near a coupling-displaced equilibrium, depending on the interaction topology. Under fully autoregressive evaluation, the learned GNN maps produce bounded rollouts over the evaluated horizon and reproduce the coupling-induced geometry of the networked attractor; the graph transformer gives the longest valid prediction time, the most accurate rate of error growth, and the most faithful state distributions during the transient on Erdős–Rényi, Watts–Strogatz, and Barabási–Albert interaction graphs. The fidelity of the post-transient statistics, with quiet periods and rare bursts, however, depends on the topology and the architecture. We use a limited amount of training data from the transient phase, and later evaluate the learned model's prediction capability on the extended post-transient regimes to test generalizability. The interaction topology affects both the true long-time dynamics, from intermittent chaos on Erdős–Rényi and Barabási–Albert graphs to nearly quiescent behavior on the Watts–Strogatz graph. Future work will consider training objectives that act directly on the long-term statistics, larger and sparser networks, and different node-level chaotic dynamics.

\vspace{0.3 cm}
\noindent Acknowledgment: The author would like to acknowledge GPT-4o/5.x and Claude Code (Sonnet, Opus models) in the implementation of different graph neural models and for editing assistance, which has been checked and verified.

\printbibliography

@article{lorenz1963deterministic,
  title={Deterministic nonperiodic flow},
  author={Lorenz, Edward N},
  journal={Journal of the Atmospheric Sciences},
  volume={20},
  number={2},
  pages={130--141},
  year={1963}
}

@article{grebogi1983crises,
  title={Crises, sudden changes in chaotic attractors, and transient chaos},
  author={Grebogi, Celso and Ott, Edward and Yorke, James A},
  journal={Physica D: Nonlinear Phenomena},
  volume={7},
  number={1-3},
  pages={181--200},
  year={1983},
  publisher={Elsevier}
}

@book{lai2011transient,
  title={Transient chaos: complex dynamics on finite time scales},
  author={Lai, Ying-Cheng and T{\'e}l, Tam{\'a}s},
  year={2011},
  publisher={Springer Science \& Business Media}
}

@article{saxena2012amplitude,
  title={Amplitude death: The emergence of stationarity in coupled nonlinear systems},
  author={Saxena, Garima and Prasad, Awadhesh and Ramaswamy, Ram},
  journal={Physics Reports},
  volume={521},
  number={5},
  pages={205--228},
  year={2012},
  publisher={Elsevier}
}

@article{benettin1980lyapunov,
  title={Lyapunov characteristic exponents for smooth dynamical systems and for Hamiltonian systems; a method for computing all of them. Part 1: Theory, Part 2: Numerical Application},
  author={Benettin, Giancarlo and Galgani, Luigi and Giorgilli, Antonio and Strelcyn, Jean-Marie},
  journal={Meccanica},
  volume={15},
  number={1},
  pages={9--20},
  year={1980},
  publisher={Springer}
}

@inproceedings{lorenz1996predictability,
  title={Predictability: A problem partly solved},
  author={Lorenz, Edward N},
  booktitle={Proc. Seminar on predictability},
  volume={1},
  number={1},
  pages={1--18},
  year={1996},
  organization={Reading}
}

@book{sparrow1982lorenz,
  title={The Lorenz Equations: Bifurcations, Chaos, and Strange Attractors},
  author={Sparrow, Colin},
  year={1982},
  publisher={Springer-Verlag}
}

@book{strogatz2018nonlinear,
  title={Nonlinear Dynamics and Chaos: With Applications to Physics, Biology, Chemistry, and Engineering},
  author={Strogatz, Steven},
  year={2018},
  publisher={CRC Press}
}

@book{hilborn2000chaos,
  title={Chaos and Nonlinear Dynamics: An Introduction for Scientists and Engineers},
  author={Hilborn, Robert C},
  year={2000},
  publisher={Oxford University Press}
}

@article{boccaletti2006complex,
  title={Complex networks: Structure and dynamics},
  author={Boccaletti, Stefano and Latora, Vito and Moreno, Yamir and Chavez, Mario and Hwang, Dong-Uk},
  journal={Physics Reports},
  volume={424},
  number={4--5},
  pages={175--308},
  year={2006}
}

@article{pecora1990synchronization,
  title={Synchronization in chaotic systems},
  author={Pecora, Louis M and Carroll, Thomas L},
  journal={Physical Review Letters},
  volume={64},
  number={8},
  pages={821--824},
  year={1990}
}

@article{bronstein2017geometric,
  title={Geometric deep learning: Going beyond Euclidean data},
  author={Bronstein, Michael M and Bruna, Joan and LeCun, Yann and Szlam, Arthur and Vandergheynst, Pierre},
  journal={IEEE Signal Processing Magazine},
  volume={34},
  number={4},
  pages={18--42},
  year={2017}
}

@inproceedings{battaglia2016interaction,
  title={Interaction networks for learning about objects, relations and physics},
  author={Battaglia, Peter and Pascanu, Razvan and Lai, Matthew and Rezende, Danilo Jimenez and others},
  booktitle={Advances in neural information processing systems},
  pages={4502--4510},
  year={2016}
}

@article{kipf2016semi,
  title={Semi-supervised classification with graph convolutional networks},
  author={Kipf, Thomas N and Welling, Max},
  journal={arXiv preprint arXiv:1609.02907},
  year={2016}
}

@article{li2018learning,
  title={Learning particle dynamics for manipulating rigid bodies, deformable objects, and fluids},
  author={Li, Yunzhu and Wu, Jiajun and Tedrake, Russ and Tenenbaum, Joshua B and Torralba, Antonio},
  journal={arXiv preprint arXiv:1810.01566},
  year={2018}
}

@article{raissi2019physics,
  title={Physics-informed neural networks: A deep learning framework for solving forward and inverse problems involving nonlinear partial differential equations},
  author={Raissi, Maziar and Perdikaris, Paris and Karniadakis, George E},
  journal={Journal of Computational physics},
  year={2019},
}

@article{sanchez2020learning,
  title={Learning to simulate complex physics with graph networks},
  author={Sanchez-Gonzalez, Alvaro and Godwin, Jonathan and Pfaff, Tobias and Ying, Rex and Leskovec, Jure and Battaglia, Peter W},
  journal={arXiv preprint arXiv:2002.09405},
  year={2020}
}

@article{schuetz2022combinatorial,
  title={Combinatorial optimization with physics-inspired graph neural networks},
  author={Schuetz, Martin JA and Brubaker, J Kyle and Katzgraber, Helmut G},
  journal={Nature Machine Intelligence},
  volume={4},
  number={4},
  pages={367--377},
  year={2022},
  publisher={Nature Publishing Group}
}

@article{bauer2015quiet,
  title={The quiet revolution of numerical weather prediction},
  author={Bauer, Peter and Thorpe, Alan and Brunet, Gilbert},
  journal={Nature},
  volume={525},
  number={7567},
  pages={47--55},
  year={2015},
  publisher={Nature Publishing Group UK London}
}

@article{bocquet2015data,
  title={Data assimilation in atmospheric chemistry models: current status and future prospects for coupled chemistry meteorology models},
  author={Bocquet, Marc and Elbern, H and Eskes, H and Hirtl, M and {\v{Z}}abkar, R and Carmichael, GR and Flemming, J and Inness, A and Pagowski, M and P{\'e}rez Cama{\~n}o, JL and others},
  journal={Atmospheric chemistry and physics},
  volume={15},
  number={10},
  pages={5325--5358},
  year={2015},
  publisher={Copernicus GmbH}
}

@article{clark2020chaos,
  title={Chaos and information in two-dimensional turbulence},
  author={Clark, Daniel and Tarra, Lukas and Berera, Arjun},
  journal={Physical Review Fluids},
  volume={5},
  number={6},
  pages={064608},
  year={2020},
  publisher={APS}
}

@article{halekotte2021transient,
  title={Transient chaos enforces uncertainty in the British power grid},
  author={Halekotte, Lukas and Vanselow, Anna and Feudel, Ulrike},
  journal={Journal of Physics: Complexity},
  volume={2},
  number={3},
  pages={035015},
  year={2021},
  publisher={IOP Publishing}
}

@article{mosheiff2023chaotic,
  title={Chaotic dynamics in spatially distributed neuronal networks generate population-wide shared variability},
  author={Mosheiff, Noga and Ermentrout, Bard and Huang, Chengcheng},
  journal={PLOS Computational Biology},
  volume={19},
  number={1},
  pages={e1010843},
  year={2023},
  publisher={Public Library of Science San Francisco, CA USA}
}

@article{li2021learning,
  title={Learning dissipative dynamics in chaotic systems},
  author={Li, Zongyi and Liu-Schiaffini, Miguel and Kovachki, Nikola and Liu, Burigede and Azizzadenesheli, Kamyar and Bhattacharya, Kaushik and Stuart, Andrew and Anandkumar, Anima},
  journal={arXiv preprint arXiv:2106.06898},
  year={2021}
}

@article{chakraborty2024divide,
  title={Divide and conquer: Learning chaotic dynamical systems with multistep penalty neural ordinary differential equations},
  author={Chakraborty, Dibyajyoti and Chung, Seung Whan and Arcomano, Troy and Maulik, Romit},
  journal={Computer Methods in Applied Mechanics and Engineering},
  volume={432},
  pages={117442},
  year={2024},
  publisher={Elsevier}
}

@article{kennedy2024data,
  title={Data-driven learning of chaotic dynamical systems using Discrete-Temporal Sobolev Networks},
  author={Kennedy, Connor and Crowdis, Trace and Hu, Haoran and Vaidyanathan, Sankaran and Zhang, Hong-Kun},
  journal={Neural Networks},
  volume={173},
  pages={106152},
  year={2024},
  publisher={Elsevier}
}

@article{pathak2018model,
  title={Model-free prediction of large spatiotemporally chaotic systems from data: A reservoir computing approach},
  author={Pathak, Jaideep and Hunt, Brian and Girvan, Michelle and Lu, Zhixin and Ott, Edward},
  journal={Physical review letters},
  volume={120},
  number={2},
  pages={024102},
  year={2018},
  publisher={APS}
}

@article{vlachas2018data,
  title={Data-driven forecasting of high-dimensional chaotic systems with long short-term memory networks},
  author={Vlachas, Pantelis R and Byeon, Wonmin and Wan, Zhong Y and Sapsis, Themistoklis P and Koumoutsakos, Petros},
  journal={Proceedings of the Royal Society A: Mathematical, Physical and Engineering Sciences},
  volume={474},
  number={2213},
  pages={20170844},
  year={2018},
  publisher={The Royal Society Publishing}
}

@inproceedings{mukherjee2022learning,
  title={Learning distributed geometric koopman operator for sparse networked dynamical systems},
  author={Mukherjee, Sayak and Nandanoori, Sai Pushpak and Guan, Sheng and Agarwal, Khushbu and Sinha, Subhrajit and Kundu, Soumya and Pal, Seemita and Wu, Yinghui and Vrabie, Draguna L and Choudhury, Sutanay},
  booktitle={Learning on Graphs Conference},
  pages={45--1},
  year={2022},
  organization={PMLR}
}

@article{velivckovic2017graph,
  title={Graph attention networks},
  author={Veli{\v{c}}kovi{\'c}, Petar and Cucurull, Guillem and Casanova, Arantxa and Romero, Adriana and Lio, Pietro and Bengio, Yoshua},
  journal={arXiv preprint arXiv:1710.10903},
  year={2017}
}

@article{xu2018powerful,
  title={How powerful are graph neural networks?},
  author={Xu, Keyulu and Hu, Weihua and Leskovec, Jure and Jegelka, Stefanie},
  journal={arXiv preprint arXiv:1810.00826},
  year={2018}
}

@article{dwivedi2020generalization,
  title={A generalization of transformer networks to graphs},
  author={Dwivedi, Vijay Prakash and Bresson, Xavier},
  journal={arXiv preprint arXiv:2012.09699},
  year={2020}
}

@article{yun2019graph,
  title={Graph transformer networks},
  author={Yun, Seongjun and Jeong, Minbyul and Kim, Raehyun and Kang, Jaewoo and Kim, Hyunwoo J},
  journal={Advances in neural information processing systems},
  volume={32},
  year={2019}
}

@article{erdHos1960evolution,
  title={On the evolution of random graphs},
  author={Erd{\H{o}}s, Paul and R{\'e}nyi, Alfr{\'e}d and others},
  journal={Publications of the},
  year={1960}
}

@article{fey2019fast,
  title={Fast Graph Representation Learning with {PyTorch Geometric}},
  author={Fey, Matthias and Lenssen, Jan E},
  journal={arXiv preprint arXiv:1903.02428},
  year={2019}
}

\section*{Supplementary Materials}

\subsubsection*{Erdős--Rényi Random Graph Model}

The interconnection structure among the $N$ nodes in the network is generated using the classical Erdős--Rényi random graph model~\cite{erdHos1960evolution}.
In this model, denoted as $G(N, p)$, each of the $\frac{N(N-1)}{2}$ possible undirected edges between pairs of nodes is included independently with probability $p \in [0,1]$.
Formally, for each unordered node pair $(i,j)$ with $i \neq j$, an edge is drawn according to
\begin{equation}
    \Pr\!\left[ (i,j) \in \mathcal{E} \right] = p, \qquad
    \Pr\!\left[ (i,j) \notin \mathcal{E} \right] = 1 - p,
\end{equation}
where $\mathcal{E}$ denotes the resulting edge set. The adjacency matrix $\mathbf{A} \in \{0,1\}^{N\times N}$ of the generated graph thus satisfies
\begin{equation}
    a_{ij} =
    \begin{cases}
        1, & \text{with probability } p,\\[4pt]
        0, & \text{with probability } 1-p,
    \end{cases}
    \qquad a_{ii} = 0.
\end{equation}

The expected degree of each node is $\mathbb{E}[k_i] = p(N-1)$, and the degree distribution follows a binomial law
\begin{equation}
    P(k) = \binom{N-1}{k} p^k (1-p)^{N-1-k},
\end{equation}
which approaches a Poisson distribution for large $N$ and small $p$.
When $p$ exceeds the critical threshold $p_c \approx \frac{\ln N}{N}$, ($N=50$ leads to $p=0.078$) the random graph becomes connected with high probability.
This model provides a statistically homogeneous topology, with all nodes having the same expected degree, making it a suitable interaction structure for studying complex interactions between attractors, and graph-based dynamical learning and message-passing architectures.

\subsubsection*{Computation of the Largest Lyapunov Exponent}

To quantify the sensitivity of the learned or simulated dynamical trajectories to small perturbations in the initial conditions, we compute the largest Lyapunov exponent (LLE) following a standard procedure. Let $\boldsymbol{l}_1(t)$ and $\boldsymbol{l}_2(t)$ denote two trajectories (here states of all nodes stacked) that are initialized with a small perturbation $\delta \boldsymbol{l}(0)$, such that $\boldsymbol{l}_2(0) = \boldsymbol{l}_1(0) + \delta \boldsymbol{l}(0)$. The instantaneous separation between the two trajectories is given by
\begin{equation}
d(t) = \left\| \boldsymbol{l}_1(t) - \boldsymbol{l}_2(t) \right\|_2.
\end{equation}
Under exponential divergence, the separation evolves as
\begin{equation}
d(t) \approx d(0) e^{\lambda_{\max} t},
\end{equation}
where $\lambda_{\max}$ denotes the largest Lyapunov exponent. Since a single pair of trajectories gives a noisy finite-time estimate, we average the logarithmic separation over an ensemble of $n$ pairs started from different initial conditions $s=1,\dots,n$,
\begin{equation}
\langle \ln d(t) \rangle = \frac{1}{n}\sum_{s=1}^{n} \ln d^{(s)}(t) \approx \langle \ln d(0) \rangle + \lambda_{\max} t,
\end{equation}
and estimate $\lambda_{\max}$ as the least-squares slope of $\langle \ln d(t) \rangle$ versus $t$ over its linear growth phase.
A $95\%$ confidence interval is obtained by resampling the $n$ initial conditions with replacement ($1000$ bootstrap samples) and refitting with the same rule.

For the true system (Section 2), all $M=100$ initial conditions are used. Each is perturbed by Gaussian noise of standard deviation $10^{-6}$ relative to the standard deviation of each state, and both trajectories are integrated for $5000$ steps with the data-generating scheme. The fit spans $t \approx 1.0$--$9.4$ and gives $\lambda_{\max}=1.09$ with 95\% confidence interval $[1.06, 1.13]$. This finite-time exponent characterizes the initial chaotic transient. The asymptotic exponent is computed with the Benettin method: after a burn-in of $50$ time units, a perturbation of norm $10^{-7}$ is evolved alongside the trajectory and rescaled to its initial norm every $50$ steps, and the exponent is the accumulated logarithmic growth divided by the elapsed time ($t=50$--$400$, $8$ test initial conditions).

\subsubsection*{Dynamical and Statistical Evaluation Metrics}

This section defines all measures used to evaluate the autoregressive rollouts in Section 3, Table \ref{tab:gnn_performance}, and Figs.~\ref{fig:error_growth}--\ref{fig:occupancy}. They fall into two groups. \emph{Dynamical} metrics compare trajectories in time: how long a rollout follows the true trajectory and how fast nearby states separate. \emph{Statistical} metrics compare the distributions of states visited over a long horizon, without regard to the order in which they are visited, i.e., the distribution of states of each node in a given dynamical regime. Both groups are needed: in a chaotic system, small perturbations and model-induced errors can be exponentially amplified, with $\lambda_{\max}$ characterizing the dominant sensitivity to infinitesimal perturbations, so pointwise agreement is only possible over a few Lyapunov times, after which a faithful model can only be expected to reproduce the statistics of the attractor.

\paragraph{Notation and aggregation.} For test initial condition $s \in \{1,\dots,S\}$ ($S=20$), node $i \in \{1,\dots,N\}$ ($N=50$), and step $k \in \{0,\dots,H\}$ ($H=5000$, $\Delta t \approx 0.01$), let $\zeta_{i,k}^{(s)} \in \mathbb{R}^3$ denote the true state and $\widehat{\zeta}_{i,k}^{(s)}$ the autoregressive rollout started from $\widehat{\zeta}^{(s)}_{0} = \zeta^{(s)}_{0}$. Rescaled states are written $\tilde{\zeta} = D^{-1}(\zeta - \mu)$, where $\mu$ and $D=\mathrm{diag}(\sigma_x,\sigma_y,\sigma_z)$ are the per-state mean and standard deviation over the training trajectories.
Unless stated otherwise, a metric $\mathcal{M}$ is first computed for every pair $(s,i)$, then averaged over the nodes, $\bar{\mathcal{M}}^{(s)} = \frac{1}{N}\sum_{i} \mathcal{M}^{(s)}_i$, and reported as mean $\pm$ standard deviation of $\bar{\mathcal{M}}^{(s)}$ over the $S$ test trajectories.

\paragraph{1) Normalized root-mean-square error and error growth.} The pointwise discrepancy at step $k$ is
\begin{equation}
    \mathrm{NRMSE}^{(s)}(k) = \Big( \frac{1}{3N} \sum_{i=1}^{N} \big\| \tilde{\zeta}^{(s)}_{i,k} - \widehat{\tilde{\zeta}}{}^{(s)}_{i,k} \big\|_2^2 \Big)^{1/2},
\end{equation}
which is dimensionless. Fig.~\ref{fig:error_growth}(a) shows its median and inter-quartile range over the test trajectories.

\paragraph{2) Valid prediction time (VPT).} The valid prediction time is the first time at which the pointwise error exceeds a threshold $\epsilon$,
\begin{equation}
    \mathrm{VPT}^{(s)} = \Delta t \cdot \min\big\{ k : \mathrm{NRMSE}^{(s)}(k) > \epsilon \big\}, \qquad \epsilon = 0.5,
\end{equation}
set to $H\Delta t$ if the threshold is never exceeded. It is reported in units of the Lyapunov time $T_\lambda = 1/\bar{\lambda} \approx {0.92}$, i.e., as $\mathrm{VPT}/T_\lambda$, where $\bar{\lambda} = 1.09$ is the largest Lyapunov exponent of the initial chaotic transient of the true system (Section 2); a value of $1$ means the rollout stays accurate for as long as an infinitesimal error in the true dynamics takes to grow by a factor $e$. VPT is computed over all nodes jointly (one value per test trajectory) and measures short-term forecast skill; it is the only pointwise metric used in the comparison.

\paragraph{3) Largest Lyapunov exponent.} $\lambda_{\max}$ quantifies the sensitivity to initial conditions of the learned map, i.e., whether the model's own dynamics is chaotic with the correct rate of separation. It is estimated for the learned map and for the true system with the same ensemble procedure (\emph{Computation of the Largest Lyapunov Exponent} above). For each test initial condition, two rollouts are started $\delta\boldsymbol{l}(0)$ apart, the separation $d(k)$ over all node states (physical units) is recorded, and $\lambda_{\max}$ is the slope of $\langle \ln d \rangle$, averaged over the $20$ test initial conditions, over its growth phase, with a $95\%$ bootstrap confidence interval. Fig.~\ref{fig:error_growth}(b) shows $\exp\langle \ln d \rangle$ for each model and the true system. A value above the true one means the learned map amplifies small errors faster than the true dynamics, which shortens its predictability horizon; a value below it means the map is too dissipative.

\paragraph{Statistical metrics: empirical distributions.} For the statistical metrics, the states of node $i$ over a window $\mathcal{K}$ of $n$ steps define the empirical measures
\begin{equation}
    \widehat{\mu}_P = \frac{1}{n}\sum_{k\in\mathcal{K}} \delta_{p_k}, \quad \widehat{\mu}_Q = \frac{1}{n}\sum_{k\in\mathcal{K}} \delta_{q_k}, \qquad p_k = \tilde{\zeta}^{(s)}_{i,k},\; q_k = \widehat{\tilde{\zeta}}{}^{(s)}_{i,k},
\end{equation}
i.e., the distributions of rescaled states visited by the true and the rolled-out trajectory in the 3-D phase space of node $i$. Two windows are used, matching the two regimes of Section 2: the initial chaotic transient, $\mathcal{K}=\{100,\dots,1000\}$ ($n=901$), and the post-transient regime, $\mathcal{K}=\{1000,\dots,5000\}$ ($n=4001$, starting $\approx 11\,T_\lambda$ after initialization). The metrics below compare $\widehat{\mu}_P$ and $\widehat{\mu}_Q$ in complementary ways. Two caveats apply. First, consecutive samples are temporally correlated, so the metrics are used as descriptive distances for comparing the models, not as statistical tests. Second, in the post-transient window the network is still contracting toward the displaced equilibrium region (Section 2), the spread of the states decreases with time.
The window statistics are therefore those of a slowly evolving distribution rather than of a strictly stationary invariant measure.
The truth and all rollouts are evaluated over the same window from the same initial conditions.

\paragraph{4) Marginal 1-Wasserstein distance ($W_1$).} For each state $j \in \{x,y,z\}$ in physical units, the 1-Wasserstein (earth mover's) distance between the 1-D marginals is
\begin{equation}
    W_1(P_j, Q_j) = \int_{-\infty}^{\infty} \big| F_{P_j}(u) - F_{Q_j}(u) \big|\, du = \int_0^1 \big| F^{-1}_{P_j}(\tau) - F^{-1}_{Q_j}(\tau) \big|\, d\tau,
\end{equation}
where $F$ and $F^{-1}$ are the empirical cumulative distribution and quantile functions. It is the minimal average distance by which probability mass must be moved to turn one distribution into the other.

\paragraph{5) Sliced Wasserstein distance (SWD).} The Wasserstein distance between the full 3-D distributions is expensive to compute; the sliced Wasserstein distance replaces it by an average of 1-D Wasserstein distances between projections,
\begin{equation}
    \mathrm{SWD}(P,Q) = \int_{\mathbb{S}^2} W_1\big(\theta_\# \widehat{\mu}_P,\, \theta_\# \widehat{\mu}_Q\big)\, d\sigma(\theta) \approx \frac{1}{L}\sum_{l=1}^{L} \frac{1}{R}\sum_{r=1}^{R} \Big| F^{-1}_{\theta_l^\top P}(\tau_r) - F^{-1}_{\theta_l^\top Q}(\tau_r) \Big|,
\end{equation}
where $\theta_\#\widehat{\mu}$ is the distribution of the projections $\theta^\top p$ onto the unit direction $\theta$, and $\sigma$ is the uniform measure on the unit sphere $\mathbb{S}^2$. We use $L=128$ fixed random directions (the same for all models) and $R=200$ quantile levels $\tau_r$ evenly spaced in $[0.0025, 0.9975]$, evaluated on the sorted projections. SWD is a metric on distributions, captures the joint 3-D structure (including correlations between $x$, $y$, and $z$, which the marginal $W_1$ misses), and is expressed in rescaled units, i.e., in multiples of the standard deviation of each variable. It is our primary distribution distance.

\paragraph{6) Maximum mean discrepancy (MMD).} The maximum mean discrepancy compares the distributions through their mean embeddings in a reproducing-kernel Hilbert space,
\begin{equation}
    \mathrm{MMD}^2(P,Q) = \mathbb{E}_{p,p'\sim P}[\kappa(p,p')] + \mathbb{E}_{q,q'\sim Q}[\kappa(q,q')] - 2\,\mathbb{E}_{p\sim P, q\sim Q}[\kappa(p,q)], \quad \kappa(a,b) = \exp\Big(-\frac{\|a-b\|_2^2}{2h^2}\Big).
\end{equation}
With the Gaussian kernel, $\mathrm{MMD}=0$ if and only if the distributions are equal. We use the standard unbiased estimator of squared MMD, which is unbiased under independent sampling; here, it serves as a descriptive distribution discrepancy, since the trajectory samples are temporally correlated:
\begin{equation}
    \widehat{\mathrm{MMD}}{}^2 = \frac{1}{m(m-1)}\sum_{a\neq b} \kappa(p_a,p_b) + \frac{1}{m(m-1)}\sum_{a\neq b} \kappa(q_a,q_b) - \frac{2}{m^2}\sum_{a,b} \kappa(p_a,q_b),
\end{equation}
on $m \approx 500$ samples taken at regular intervals from each window. The bandwidth $h$ is the median pairwise distance between the true samples (median heuristic), computed from the truth only so that it is identical for all models.

\paragraph{7) Jensen--Shannon divergence (JSD) of occupancy histograms.} The phase space is partitioned into a fixed grid of $20\times20\times20$ cells spanning, for each state, the range of the rescaled training data extended by $0.5$, plus one overflow cell for states outside the grid. With $\pi_P$ and $\pi_Q$ the fractions of samples in each cell (occupancy probabilities) and $\pi_M = \frac{1}{2}(\pi_P + \pi_Q)$,
\begin{equation}
    \mathrm{JSD}(P,Q) = \frac{1}{2}\,\mathrm{KL}(\pi_P \,\|\, \pi_M) + \frac{1}{2}\,\mathrm{KL}(\pi_Q \,\|\, \pi_M), \qquad \mathrm{KL}(\pi \,\|\, \pi') = \sum_{c} \pi_c \log_2 \frac{\pi_c}{\pi'_c}.
\end{equation}

\subsubsection*{Common Architecture of the Autoregressive Models}

All four models map the rescaled state $\tilde{\zeta}_i$ of every node at time $t_k$ to the scaled increment in \eqref{eq:residual_map}. The input projection $\mathrm{fc}_1: \mathbb{R}^{3} \rightarrow \mathbb{R}^{h}$ ($h=256$) with ReLU is followed by three graph layers, each wrapped in a skip connection, $\mathbf{H}^{(l+1)} = \mathbf{H}^{(l)} + \sigma\big(\mathrm{BN}(\mathrm{Conv}^{(l)}(\mathbf{H}^{(l)}, \mathcal{E}))\big)$, with batch normalization (BN) after the first two layers, and the output projection $\mathrm{fc}_2: \mathbb{R}^{h} \rightarrow \mathbb{R}^{3}$. The skip connections preserve each node's own state through the network, which the local Lorenz dynamics depend on; without them, the neighborhood averaging of GCN and GAT prevented the one-step map from being learned. The edge set contains both directions of each undirected Erdős–Rényi edge. No dropout is used for the autoregressive models. The four implementations differ only in $\mathrm{Conv}^{(l)}$, as detailed below.

\subsubsection*{Graph Convolutional Network (GCN) Implementation}

The GCN-based model serves as a baseline architecture to capture spatial
dependencies across the networked chaotic nodes using spectral graph
convolutions. The implementation follows the design below:

\begin{itemize}
    \item \textbf{Input transformation:}
    Each node’s rescaled state
    $\mathbf{x}_i \in \mathbb{R}^{3}$ is first projected into
    a latent feature space of dimension $h$ through a linear layer
    $\mathrm{fc}_1: \mathbb{R}^{3} \rightarrow \mathbb{R}^{h}$,
    followed by a ReLU activation.

    \item \textbf{Graph convolutional layers:}
    Three stacked $\mathrm{GCNConv}$ layers are employed to propagate and
    aggregate information across neighboring nodes based on the
    graph topology $\mathcal{G}=(\mathcal{V},\mathcal{E})$.
    For layer $l$, the node embeddings are updated as:
    \[
        \mathbf{H}^{(l+1)} =
        \sigma\!\left(
        \widetilde{\mathbf{D}}^{-\frac{1}{2}}
        \widetilde{\mathbf{A}}
        \widetilde{\mathbf{D}}^{-\frac{1}{2}}
        \mathbf{H}^{(l)} \mathbf{W}^{(l)}
        \right),
    \]
    where $\widetilde{\mathbf{A}} = \mathbf{A} + \mathbf{I}$ is the adjacency
    matrix with self-loops,
    $\widetilde{\mathbf{D}}$ is its degree matrix,
    $\mathbf{W}^{(l)}$ is the learnable weight matrix, and
    $\sigma(\cdot)$ is the ReLU activation function.
    Batch normalization is applied after the first two layers to stabilize
    training, and each layer is wrapped in a skip connection.

    \item \textbf{Output projection:}
    The resulting latent representation of each node is passed through a
    fully connected layer
    $\mathrm{fc}_2: \mathbb{R}^{h} \rightarrow \mathbb{R}^{3}$
    that outputs the scaled one-step increment of its state, Eq.~\eqref{eq:residual_map}.

\end{itemize}

\subsubsection*{Graph Attention Network (GAT) Implementation}

The GAT-based model extends the convolutional framework by incorporating
attention mechanisms that allow nodes to assign adaptive importance weights
to their neighbors. The architecture is implemented as follows:

\begin{itemize}
\item Input transformations and output projections are the same as GCN.

    \item \textbf{Graph attention layers:} Three stacked
    $\mathrm{GATConv}$ layers are employed, each with
    $8$ attention heads and hidden dimensionality $h/8$ per head.
    The multi-head outputs are concatenated and passed through
    ReLU activations and batch normalization:
    \[
        \mathbf{H}^{(l+1)} =
        \sigma\!\left(
        \mathrm{BatchNorm}\big(
        \mathrm{GATConv}^{(l)}(\mathbf{H}^{(l)}, \mathcal{E})
        \big)
        \right),
    \]
    where $\mathcal{E}$ denotes the graph edges and
    $\sigma(\cdot)$ is the ReLU activation.
    Batch normalization follows the first two layers, and each layer is
    wrapped in a skip connection.

\end{itemize}

\subsubsection*{Graph Isomorphism Network (GIN) Implementation}

The GIN-based architecture extends the message-passing framework by employing
multi-layer perceptrons (MLPs) within each graph convolutional layer, enabling
a more expressive and discriminative node embedding process. The implementation
details are as follows:

\begin{itemize}

\item Input transformations and output projections are the same as before.

    \item \textbf{Graph Isomorphism layers:}
    Three $\mathrm{GINConv}$ layers are applied sequentially, each equipped
    with an internal MLP that transforms the aggregated neighborhood features.
    For layer $l$, the GIN update rule is given by:
    \[
        \mathbf{H}^{(l+1)} =
        \mathrm{MLP}^{(l)}\!\left(
        (1 + \epsilon)\mathbf{H}^{(l)} +
        \sum_{j \in \mathcal{N}(i)} \mathbf{H}^{(l)}_j
        \right),
    \]
    where $\epsilon$ is a learnable scalar parameter,
    $\mathcal{N}(i)$ denotes the set of neighboring nodes of node $i$,
    and $\mathrm{MLP}^{(l)}(\cdot)$ represents a two-layer perceptron
    with ReLU nonlinearity.
    Batch normalization is applied after the first two GIN layers, and
    each layer is wrapped in a skip connection.

\end{itemize}

\subsubsection*{Graph Transformer (GT) Implementation}

The Graph Transformer model extends the attention-based message-passing
framework with multi-head scaled dot-product (query--key--value) attention
over graph neighborhoods (no edge attributes are used); stacking layers
propagates information beyond immediate neighbors. The implementation
details are summarized below:

\begin{itemize}

\item Input transformations and output projections are the same as before.

    \item \textbf{Transformer-based convolutional layers:}
    Three $\mathrm{TransformerConv}$ layers are employed, each incorporating
    $4$ attention heads. For layer $l$, the node representation is updated via:
    \[
        \mathbf{H}^{(l+1)}_i =
        \mathbf{W}_R \mathbf{H}^{(l)}_i +
        \bigg\Vert_{m=1}^{M}
        \sum_{j \in \mathcal{N}(i)}
        \alpha_{ij}^{(m)} \,
        \mathbf{W}_V^{(m)} \mathbf{H}^{(l)}_j,
    \]
    where $M$ denotes the number of attention heads, $\mathbf{W}_V^{(m)}$ is the value projection of head $m$, and $\mathbf{W}_R$ is the root weight. With the queries and keys
    $\mathbf{q}_i^{(m)} = \mathbf{W}_Q^{(m)} \mathbf{H}^{(l)}_i$ and $\mathbf{k}_j^{(m)} = \mathbf{W}_K^{(m)} \mathbf{H}^{(l)}_j$, the attention coefficients are the scaled dot products
    \[
        \alpha_{ij}^{(m)} =
        \mathrm{softmax}_{j \in \mathcal{N}(i)} \!\left(
        \frac{(\mathbf{q}_i^{(m)})^\top \mathbf{k}_j^{(m)}}{\sqrt{d_m}}
        \right),
    \]
    with head dimension $d_m = h/M = 64$.
    Batch normalization is applied after the first two layers,
    and each layer is wrapped in a skip connection. In addition, the
    \texttt{TransformerConv} layer adds a learned linear transform of the
    node's own features to the attention output (root weight).

\end{itemize}

\subsubsection*{Additional Results on ER Topology}

\begin{figure}[h!]
    \centering
    \includegraphics[width=0.9\linewidth]{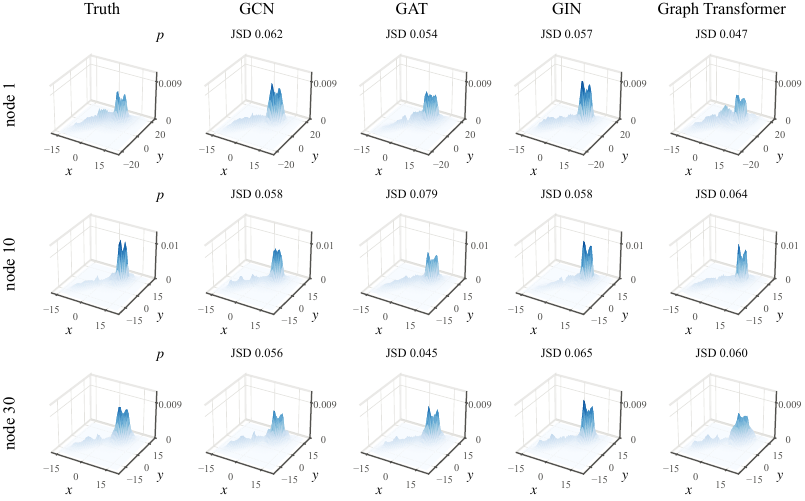}
    \\[4pt]
    \includegraphics[width=0.9\linewidth]{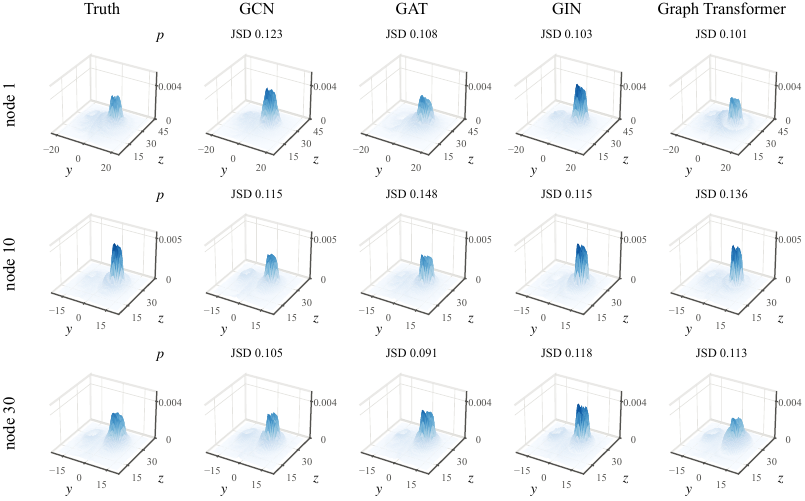}
    \caption{Initial chaotic transient: occupancy densities in the $x$--$y$ (top) and $y$--$z$ (bottom) planes, in the same format as Fig.~\ref{fig:occupancy}.}
    \label{fig:supp_transient_occ}
\end{figure}

\begin{figure}[h!]
    \centering
    \includegraphics[width=0.9\linewidth]{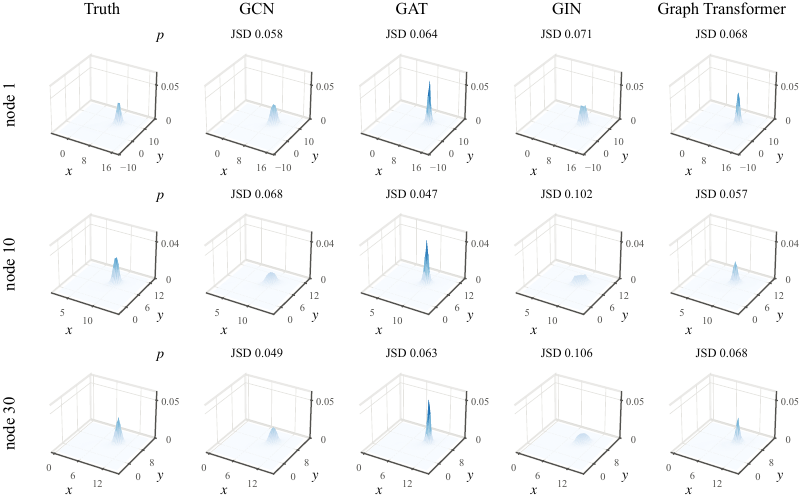}
    \\[4pt]
    \includegraphics[width=0.9\linewidth]{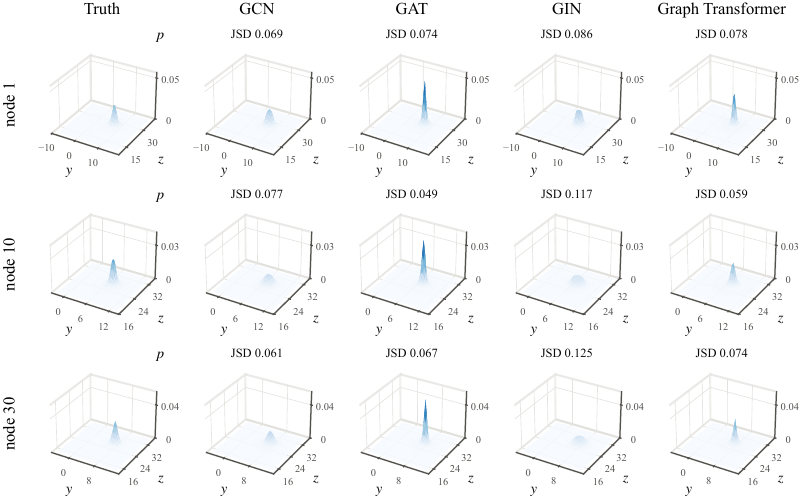}
    \caption{Post-transient regime: occupancy densities in the $x$--$y$ (top) and $y$--$z$ (bottom) planes, in the same format as Fig.~\ref{fig:occupancy}.}
    \label{fig:supp_occ}
\end{figure}

Figs.~\ref{fig:supp_transient_occ} and \ref{fig:supp_occ} complement Section 3 with the occupancy densities in the $x$--$y$ and $y$--$z$ planes during the initial chaotic transient and in the post-transient regime.

\subsubsection*{Additional Results: Other Interaction Topologies}

\begin{figure}[h!]
    \centering
    \includegraphics[width=0.9\linewidth]{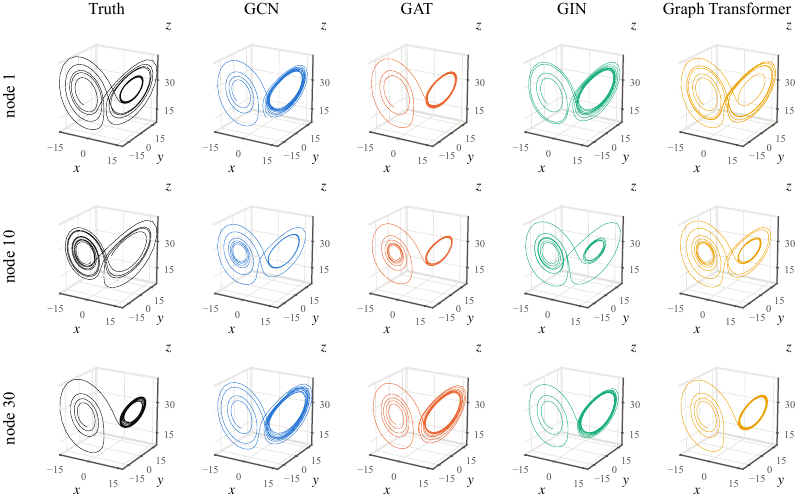}
    \\[4pt]
    \includegraphics[width=0.9\linewidth]{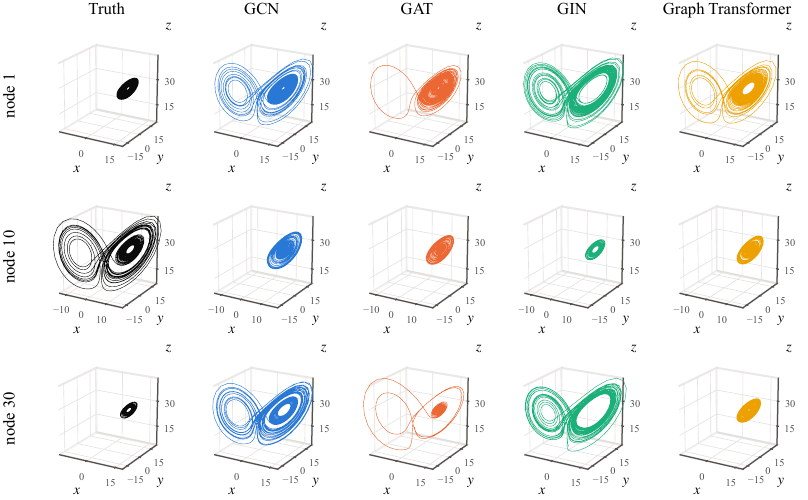}
    \caption{Watts–Strogatz graph: phase portraits of nodes $1$, $10$, and $30$ for one test initial condition during the initial chaotic transient (top) and in the post-transient regime (bottom), in the same format as Fig.~\ref{fig:portraits}. In the ground truth, node $10$ is still in a delayed transient at the start of the post-transient window: it visits the opposite lobe until $t\approx 28$ and then remains on the main lobe, as do all nodes of this trajectory after $t\approx 50$. None of the learned models reproduces this late switching for node $10$.}
    \label{fig:topo_portraits_ws}
\end{figure}

\begin{figure}[h!]
    \centering
    \includegraphics[width=0.9\linewidth]{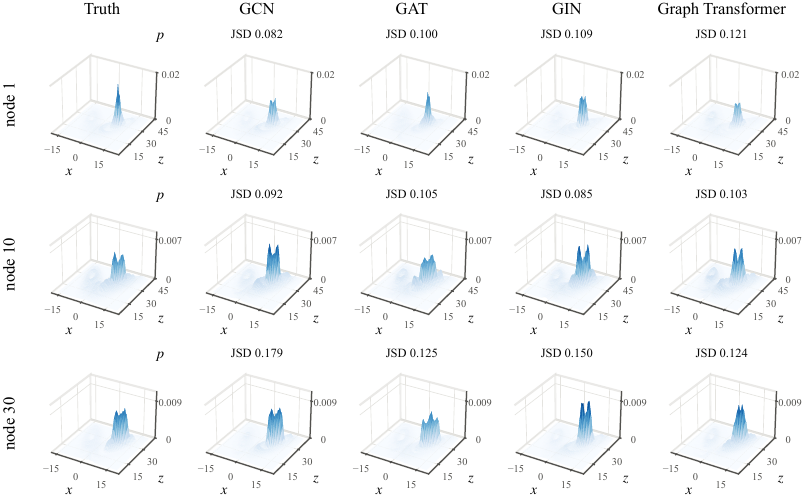}
    \\[4pt]
    \includegraphics[width=0.9\linewidth]{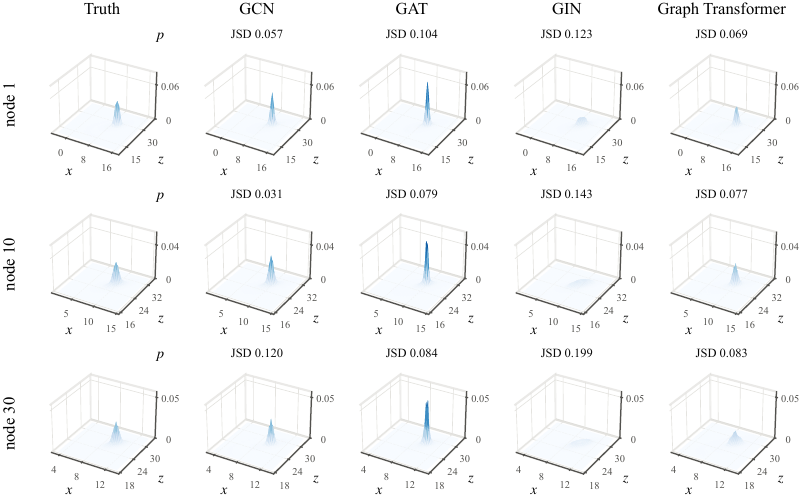}
    \caption{Watts–Strogatz graph: occupancy densities in the $x$--$z$ plane during the initial chaotic transient (top) and in the post-transient regime (bottom), in the same format as Fig.~\ref{fig:occupancy}. The graph transformer places visibly more probability on the opposite lobe than the ground truth in the post-transient regime.}
    \label{fig:topo_occ_ws}
\end{figure}

\begin{figure}[h!]
    \centering
    \includegraphics[width=0.9\linewidth]{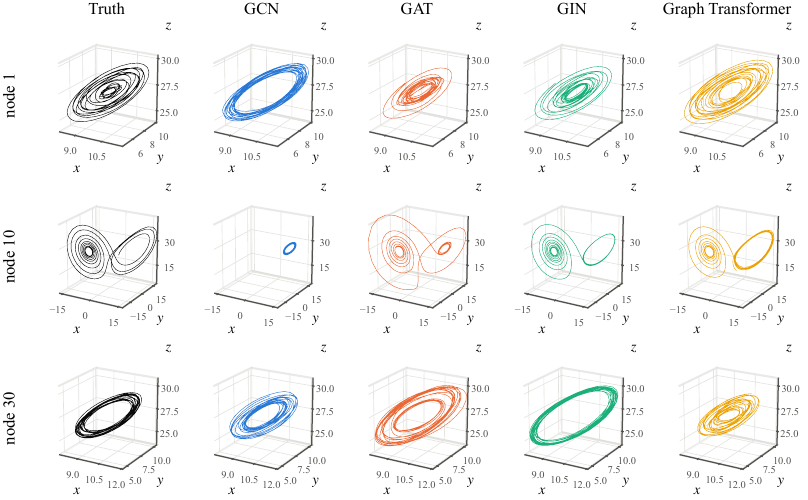}
    \\[4pt]
    \includegraphics[width=0.9\linewidth]{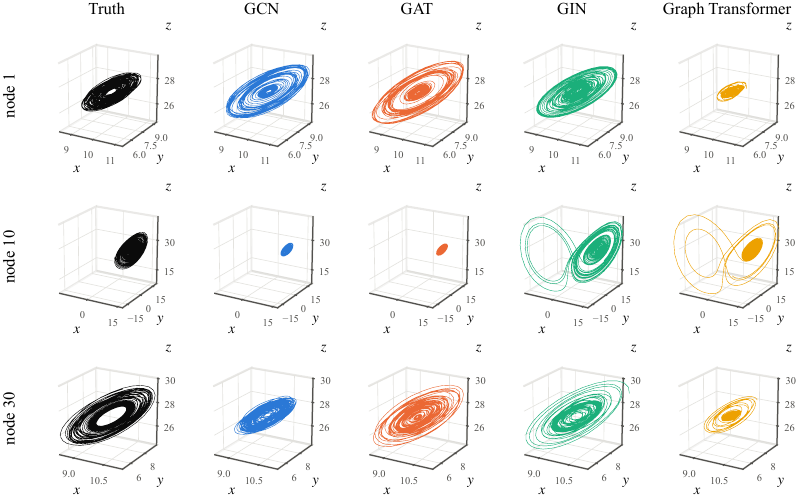}
    \caption{Barabási–Albert graph: phase portraits of nodes $1$, $10$, and $30$ for one test initial condition during the initial chaotic transient (top) and in the post-transient regime (bottom), in the same format as Fig.~\ref{fig:portraits}.}
    \label{fig:topo_portraits_ba}
\end{figure}

\begin{figure}[h!]
    \centering
    \includegraphics[width=0.9\linewidth]{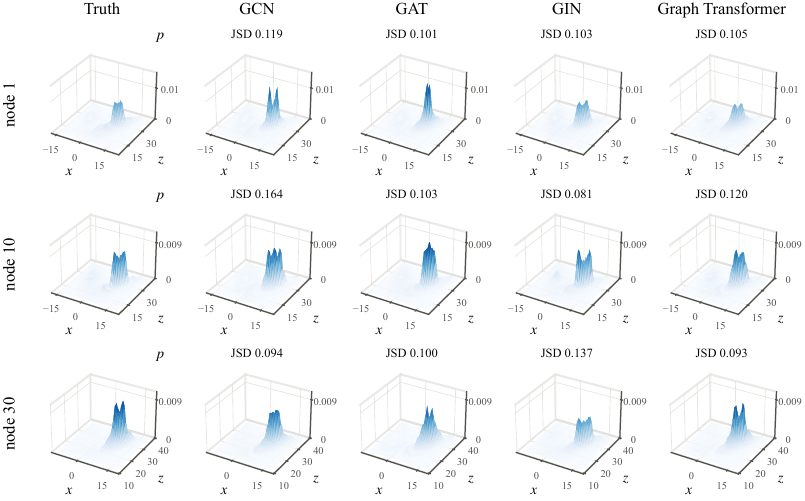}
    \\[4pt]
    \includegraphics[width=0.9\linewidth]{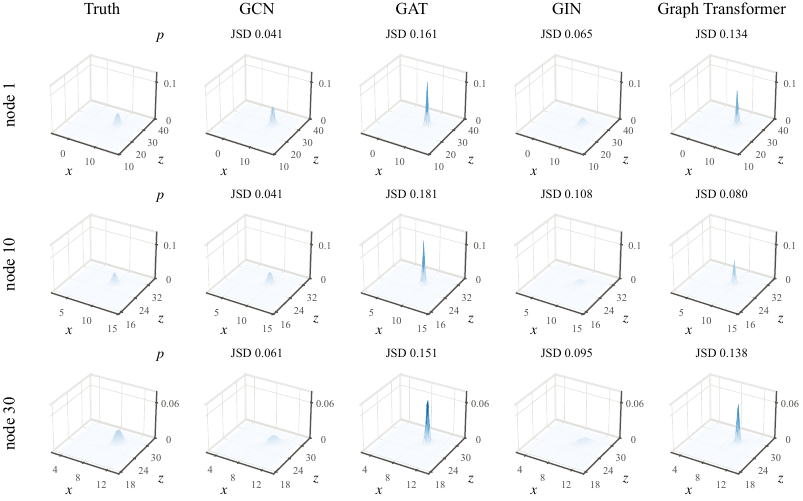}
    \caption{Barabási–Albert graph: occupancy densities in the $x$--$z$ plane during the initial chaotic transient (top) and in the post-transient regime (bottom), in the same format as Fig.~\ref{fig:occupancy}.}
    \label{fig:topo_occ_ba}
\end{figure}

Figs.~\ref{fig:topo_portraits_ws}--\ref{fig:topo_occ_ba} show, for the Watts–Strogatz and Barabási–Albert graphs of Section \ref{sec:topology}, the phase portraits and the occupancy densities in the $x$--$z$ plane during the initial chaotic transient and in the post-transient regime, in the same format as Figs.~\ref{fig:portraits} and \ref{fig:occupancy}.

\end{document}